\documentclass[journal,onecolumn,11pt,draftclsnofoot]{IEEEtran}
\usepackage{amsmath,amssymb}
\usepackage{graphicx}
\usepackage{cite}
\usepackage{array}
\usepackage{url}
\usepackage{orcidlink}

\newtheorem{theorem}{Theorem}
\newtheorem{lemma}{Lemma}
\newtheorem{proposition}{Proposition}
\newtheorem{corollary}{Corollary}
\newcommand{\E}{\mathbb{E}}
\newcommand{\lw}[1]{\underline{#1}}
\newcommand{\up}[1]{\overline{#1}}
\newlength{\figw}
\begin{document}

\title{New Bounds on the Equal-Rate Capacity of the Binary Multiplying Channel}

\author{Alejandro Gonzalez-Garrido, (Senior Member, IEEE), \orcidlink{0000-0002-4695-8797}%
\thanks{Manuscript received xx Month 20xx; revised xx Month 20xx; accepted xx Month 20xx.}%
}

\markboth{IEEE TRANSACTIONS ON INFORMATION THEORY}{AUTHOR: NEW BOUNDS ON THE EQUAL-RATE CAPACITY OF THE BINARY MULTIPLYING CHANNEL}

\maketitle

\begin{abstract}
The binary multiplying channel, in which two terminals send binary symbols and both observe their product, is the simplest two-way channel whose capacity region is unknown. For its equal-rate point, the best bounds in the literature are 0.63077 bit per transmission from below (1998) and 0.64628 from above (1989). An earlier outer bound, given by Zhang, Berger, and Schalkwijk in 1986, could not be evaluated, because the alphabets of its auxiliary random variables are not bounded; it was conjectured not to exceed 0.64. This paper improves the lower bound and evaluates that outer bound. For the lower bound, bootstrapping strategies are formulated as strategies of a finite game on a product of L-shaped message regions, their rate is evaluated exactly, and they are improved by best-response dynamic programming; the search yields the equal-rate point 0.63117. The outer bound is written as a concave maximization over the probability measures on the unit square, the joint laws of two conditional input probabilities. Every feasible point of the dual problem is a certificate, which is evaluated rigorously by branch and bound. The value of the bound lies between 0.639082 and 0.639091, which confirms the conjecture and gives the upper bound 0.6391. The interval between the best bounds shrinks by 49\%. A comparison shows where the remaining gap lies: the upper bound allows every unresolved L-shaped region to be resolved by one nearly ideal transmission, whereas the known strategies make fewer than half as many such transmissions. Strategies, certificate, and verification programs are provided.
\end{abstract}


\section{Introduction}
\IEEEPARstart{T}{he} two-way channel (TWC), introduced by Shannon in 1961 \cite{shannon61}, is the oldest multiterminal channel model: two terminals exchange messages over a common channel, and each of them is a sender and a receiver at the same time. Its capacity region is still unknown in general. The simplest instance for which Shannon's inner and outer bounds differ is the binary multiplying channel (BMC), which Shannon attributes to Blackwell: the terminals send binary symbols $x_1$ and $x_2$, and both observe the product $y=x_1x_2$. At the equal-rate point, $R_1=R_2$, the two bounds of \cite{shannon61} are $0.61695$ and $0.69424$ bit per transmission.

Schalkwijk showed that the inner bound is not tight. His 1982 strategy, which resolves the two messages by successive divisions of the unit square, achieves $0.61914$ \cite{sch82}, and its bootstrapped version, in which one division is replaced by Slepian--Wolf coded side information \cite{sw73}, achieves $0.63056$ \cite{sch83}. The 1983 strategy was at first conjectured to be optimal; resolutions of the unit square that improve its rate in the eighth decimal place showed that it is not \cite[Summary and Sec.~5.3]{meeuwissen98}. In 1995, Meeuwissen, Schalkwijk, and Bloemen reached $0.63072$ with a more elaborate bootstrapped strategy \cite{msb95,smb95,bloemen96}, and Meeuwissen's dissertation of 1998 reports $0.63077$ for a variant of it; the resolution sequence of this variant is given as a drawing to scale, without its parameters, and the verification of the rate is left to the reader \cite[Sec.~6.5]{meeuwissen98}. Strategies of fixed length, which correspond to the derived channels of \cite{shannon61}, approach these values only slowly; for instance, $0.62496$ is reported for blocks of seven transmissions \cite{kort97}. General coding schemes for TWCs are also known. The achievable region of Han \cite{han84} exceeds Shannon's inner bound for some channels, but its evaluation for the BMC was left open there. The region of Sabag and Permuter \cite{sabag18}, which is defined through two auxiliary graphs, contains the equal-rate point $0.6191$ of the 1982 strategy, and no better point of it is reported. To the best of our knowledge, no equal-rate point above $0.63077$ has been reported for the BMC, whose capacity region remains open \cite{gu21}.

\begin{figure}[!t]
\centering
\includegraphics[width=\figw]{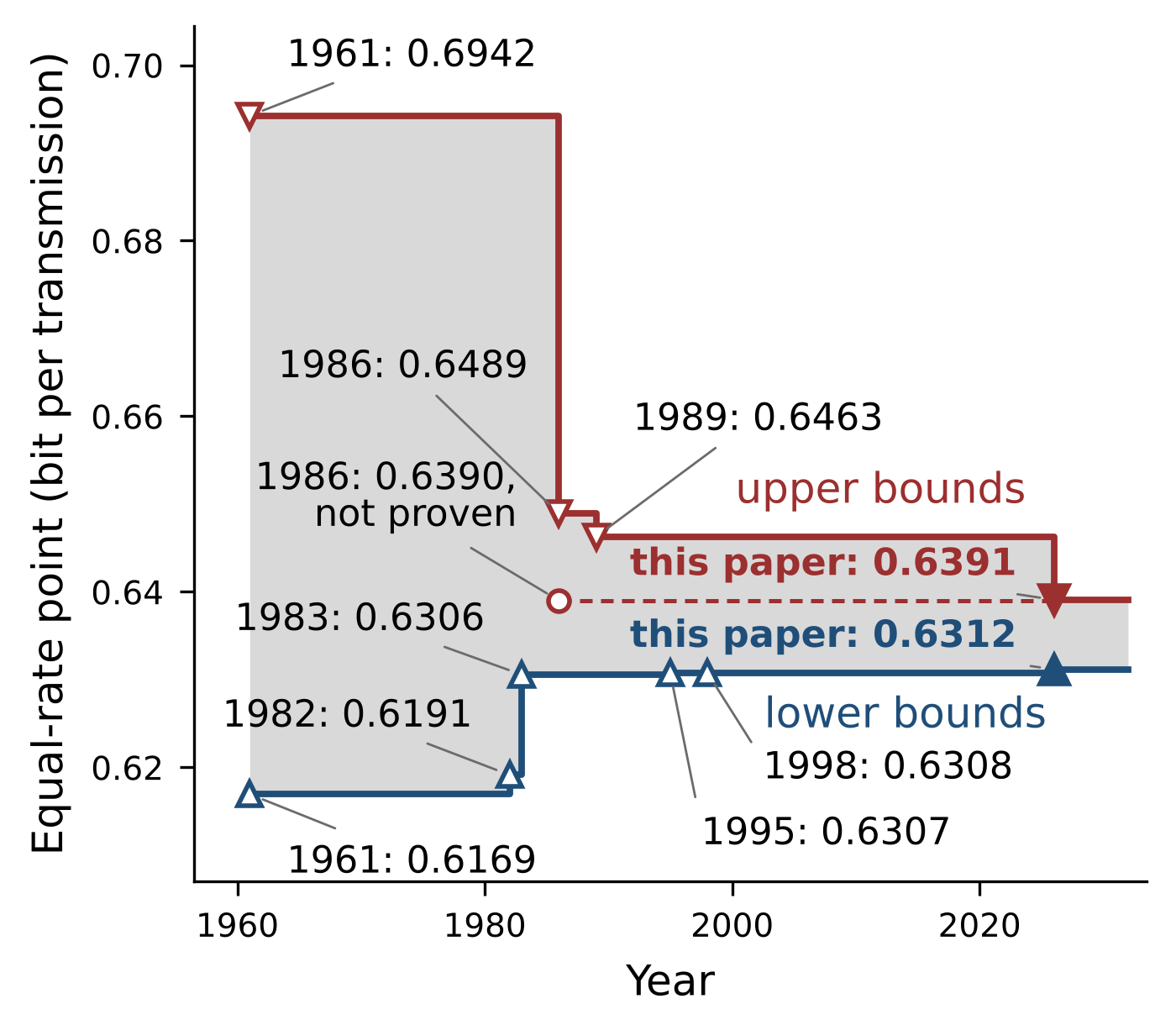}
\caption{Best bounds on the equal-rate capacity of the BMC by year of publication: Shannon \cite{shannon61} (1961), Schalkwijk \cite{sch82,sch83} (1982 and 1983), Zhang \emph{et al.} \cite[Th.~3]{zbs86} (1986), Hekstra and Willems \cite{hw89} (1989), Meeuwissen \emph{et al.} \cite{msb95} (1995), Meeuwissen \cite{meeuwissen98} (1998), and this paper. The labels give the values to four decimals; the value of 1998 is the one reported in \cite{meeuwissen98}. The circle and the dashed line mark the value that \cite{zbs86} computed for its Theorem~1 with three-letter auxiliary alphabets; it was not known to be an upper bound, and Section~\ref{sec:eval} shows that it is one. The shaded band is the interval between the best bounds; it had not changed since 1998, and it is now 49\% narrower.}
\label{fig:history}
\end{figure}

On the converse side, the first improvements on Shannon's outer bound are due to Zhang, Berger, and Schalkwijk \cite{zbs86}. Their main result \cite[Th.~1]{zbs86} involves two auxiliary random variables whose alphabets could not be bounded, so that it could not be evaluated. For the BMC, they computed what it gives when these alphabets are restricted, namely, $0.63592$ with two letters and $0.6390$ with three and with four letters, and they conjectured that its value does not exceed $0.64$. As larger alphabets could not be excluded, the numbers that were established as upper bounds are those of two weaker but computable theorems of the same paper, $0.67060$ and $0.64891$ \cite[Ths.~2 and~3]{zbs86}. Hekstra and Willems then obtained $0.64628$ with the dependence balance bound and an adaptive parallel channel \cite{hw89}, and Tandon and Ulukus found that binary adaptive parallel channels yield no better value in that bound \cite{tu07}; they still describe \cite[Th.~1]{zbs86} as incomputable. Dependence balance bounds have since been generalized to networks with auxiliary receivers \cite{gk26}; adaptive auxiliary receivers are listed there as an open problem, and the BMC is not considered. The interval between the best bounds, from $0.63077$ to $0.64628$, is the one that \cite[Sec.~6.5]{meeuwissen98} states, and the value $0.64$ of \cite{zbs86} is still quoted as a conjecture there \cite[Sec.~8.4]{meeuwissen98}; it has thus not changed since 1998 (Fig.~\ref{fig:history}).

This paper improves the lower bound and settles the value of the bound of \cite[Th.~1]{zbs86} at the equal-rate point, which thereby becomes the best upper bound. The contributions are as follows.
\begin{enumerate}
\item \emph{Lower bound:} The bootstrapping strategies of \cite{sch83,msb95,smb95,bloemen96} are formulated as strategies of a finite two-player game played on a product of L-shaped message regions, their rate is evaluated exactly, and a strategy is improved by a best-response dynamic program followed by a joint reoptimization of all probabilities (Section~\ref{sec:lower}). Starting from the 1995 strategy, the search yields $R_1=R_2=0.631165$, and $0.631169$ with level-dependent fractions.
\item \emph{Upper bound:} The outer bound of \cite[Th.~1]{zbs86} is rederived for the BMC in terms of the conditional input probabilities of the two terminals: the rate of each terminal is limited by the new randomness of its own inputs and by the uncertainty of the other terminal about the output (Theorem~\ref{thm:main}). In this form, the bound is a concave maximization over the probability measures on the unit square, in which the alphabets of the auxiliary random variables play no role (Section~\ref{sec:upper}).
\item \emph{Evaluation:} A dual formulation is given in which every pair of a weight and a function on the unit interval is a certificate, and a certificate is evaluated by branch and bound in interval arithmetic. The value $B$ of the bound at the equal-rate point satisfies $0.639082\le B\le0.639091$, so that the equal-rate capacity is at most $0.6391$ (Section~\ref{sec:eval}). This settles the evaluation that was left open in \cite{zbs86}: the conjecture that the bound does not exceed $0.64$ is true, the values computed there for small alphabets are confirmed, and three letters give the value of the bound to within $10^{-5}$.
\item \emph{Comparison:} The extremal law of the upper bound and the strategies of the lower bound are described in the same terms, which shows where the remaining gap lies. The upper bound is also written as a potential-function certificate; in this form, its value is confirmed with states of codes with two transmissions, and what a sharper converse has to add is stated precisely (Section~\ref{sec:compare}).
\end{enumerate}
Together, the interval for the equal-rate capacity becomes $[0.631168,0.639091]$, with both ends rounded outward; its width shrinks from $0.01551$ to $0.00792$, that is, by 49\%.

Three remarks on the status of these results are in order. First, the lower bound is numerical: it is a local optimum within the bootstrapping framework. Its achievability rests on the bootstrapping argument of \cite{sch83,msb95,smb95,bloemen96}; Section~\ref{sec:boot} states this argument as a proposition that covers the strategies of this paper, and Appendix~\ref{app:boot} proves it. Second, the outer bound itself is not new. Theorem~\ref{thm:main} is \cite[Th.~1]{zbs86} for the BMC, written in terms of conditional input probabilities, and its proof in Section~\ref{sec:upper} has the same main steps as the proof in \cite{zbs86}; it is included because it gives the bound in the form in which it can be evaluated and because its intermediate identities are needed in Section~\ref{sec:compare}. New on the converse side are the reduction to laws on the unit square, the dual certificates and the rigorous evaluation, the description of the extremal law, and the potential-function form of Section~\ref{sec:potential}. As the value of the bound is now known, a better upper bound at the equal-rate point needs an ingredient that \cite[Th.~1]{zbs86} does not have. Third, the evaluations are computer-assisted. The bound on the certificate and the rates of the strategies are established in interval arithmetic with outward rounding, so that the stated interval does not depend on floating-point rounding; the searches that produced the strategy and the certificate use ordinary floating-point arithmetic, which is immaterial for the validity of the results. All programs and data are provided as supplementary material (Appendix~\ref{app:files}).

Section~\ref{sec:prelim} recalls the channel model, divisions, bootstrapping, and the known outer bounds. Sections~\ref{sec:lower}--\ref{sec:compare} contain the four contributions, and Section~\ref{sec:concl} concludes the paper.

\section{Preliminaries}\label{sec:prelim}
\subsection{Channel, Codes, and Capacity Region}\label{sec:model}
An $(n,M_1,M_2)$ code for the BMC consists of encoding functions $f_{ki}$, $k\in\{1,2\}$, $i\in\{1,\dots,n\}$, and of two decoding functions. The messages $W_1$ and $W_2$ are independent, and $W_k$ is uniform on $\{1,\dots,M_k\}$. At time $i$, terminal $k$ sends $X_{ki}=f_{ki}(W_k,Y^{i-1})$, where $Y^{i-1}=(Y_1,\dots,Y_{i-1})$, and both terminals observe $Y_i=X_{1i}X_{2i}$. After $n$ transmissions, terminal~2 estimates $W_1$ from $(W_2,Y^n)$, and terminal~1 estimates $W_2$ from $(W_1,Y^n)$. A rate pair $(R_1,R_2)$ is achievable if, for every $\epsilon>0$ and all sufficiently large $n$, there is an $(n,M_1,M_2)$ code with $\log_2M_k\ge nR_k$ and with error probabilities at most $\epsilon$. The capacity region $\mathcal{C}$ is the closure of the set of achievable rate pairs, and the equal-rate capacity is $R^*=\max\{R:(R,R)\in\mathcal{C}\}$.

Let $h(p)=-p\log_2p-(1-p)\log_2(1-p)$ denote the binary entropy function. For the BMC, Shannon's inner bound is the convex hull of the rate pairs $(I(X_1;Y|X_2),I(X_2;Y|X_1))=(b\,h(a),a\,h(b))$ of independent inputs with $\Pr\{X_1=1\}=a$ and $\Pr\{X_2=1\}=b$, and his outer bound consists of the pairs $(I(X_1;Y|X_2),I(X_2;Y|X_1))$ of arbitrary joint input laws \cite{shannon61}. The equal-rate points of the two bounds are $\max_aa\,h(a)=0.616949$ and $\log_2[(1+\sqrt5)/2]=0.694242$; the latter is attained by a joint law that gives no probability to the input pair $(0,0)$.

Shannon also gave a limiting expression for the capacity region \cite[Th.~5]{shannon61}: the inner bound of the $n$th derived channel, whose input letters are the strategies for $n$ uses of the original channel, divided by $n$, converges to $\mathcal{C}$ as $n\to\infty$. In the present notation, for every $n$ and for all encoding functions with independent messages of arbitrary laws, the rate pair
\begin{equation}
\Bigl(\frac{1}{n}I(W_1;Y^n|W_2),\ \frac{1}{n}I(W_2;Y^n|W_1)\Bigr)\label{eq:limit}
\end{equation}
is achievable, and, by Fano's inequality, every achievable rate pair is dominated by limits of such pairs. Fixed-length strategies for the BMC have been optimized numerically on this basis \cite{kort97}.

\subsection{Divisions}
Following \cite{sch82}, the messages of the two terminals are represented by independent points $\theta_1$ and $\theta_2$, uniform on $[0,1)$, and the terminals refine their knowledge of each other's point by successive \emph{divisions}. In a division, terminal $t$ sends $x_t\in\{0,1\}$, a function of $\theta_t$ and of its past observations, and both terminals observe $y=x_1x_2$. A terminal that sends 1 learns the input of the other terminal, whereas a terminal that sends 0 learns nothing. Hence, the information that a division transfers to terminal~2 is
\begin{equation}
I(\Theta_1;Y\mid V_2)=\Pr\{X_2=1\}\,H(X_1\mid V_2,X_2=1), \label{eq:info}
\end{equation}
where $V_2$ denotes all that terminal~2 knows before the division, including $\theta_2$.

\begin{figure}[!t]
\centering
\includegraphics[width=\figw]{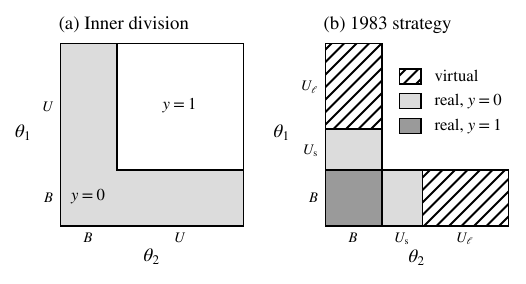}
\caption{Unit square of the message points, drawn to scale for $a=0.69070$ and $s=0.32060$. (a) Inner division: output 1 leaves the square $U\times U$ and output 0 leaves the L-shaped region. (b) 1983 strategy \cite{sch83} on the L-shaped region: the hatched rectangles are split off by a virtual division, and one real division resolves the rest.}
\label{fig:square}
\end{figure}

In an \emph{inner division}, each terminal sends 1 if its point lies in a fraction $a$ of its current interval (class $U$) and 0 otherwise (class $B$), as in Fig.~\ref{fig:square}(a). By \eqref{eq:info}, it transfers $I_{\mathrm{i}}(a)=a\,h(a)$ bits in each direction. With probability $a^2$ the output is 1, the region of the pairs $(\theta_1,\theta_2)$ that are still possible is a rectangle, and the strategy is applied to it anew. With probability $q(a)=1-a^2$ the output is 0 and the region is L-shaped: the class pairs $(U,B)$, $(B,U)$, and $(B,B)$ remain.

In an L-shaped region, the inputs of the two terminals can be made dependent, and a division can be more efficient. With dependent inputs, a division transfers up to $0.694242$ bit in each direction, which is the value of Shannon's outer bound.

\subsection{Bootstrapping}\label{sec:boot}
A division in which the input pair $(0,0)$ cannot occur reveals to each terminal the input of the other. Schalkwijk \cite{sch83} observed that such a division need not be transmitted. For a block of $n$ independent copies of it, terminal~1 can describe its $n$ inputs to terminal~2 with about $nH(X_1\mid V_2)$ bits by Slepian--Wolf coding \cite{sw73}, \cite[Th.~5.1]{bloemen96}, and these bits are sent as new messages with the same strategy; terminal~2 proceeds likewise. Such a \emph{virtual} (bootstrapped) division costs no transmission of its own, and the information that it conveys travels at the rate of the strategy itself. If one pass of a strategy uses $N$ real transmissions and transfers, in each direction, $I_{\mathrm{r}}$ bits by real divisions and $I_{\mathrm{v}}$ bits by virtual divisions, then a fraction $I_{\mathrm{v}}/(I_{\mathrm{r}}+I_{\mathrm{v}})$ of the transferred bits returns as new message bits. Summing the resulting geometric series, a message bit costs $N/I_{\mathrm{r}}$ transmissions, and the rate is
\begin{equation}
R=\frac{I_{\mathrm{r}}}{N}, \label{eq:rate}
\end{equation}
that is, virtual divisions count neither as transmissions nor as information \cite[Def.~5.8]{bloemen96}.

On the BMC, a division can be bootstrapped if and only if it has no $(0,0)$ input pair, and any other division splits into two that can, in each of which one terminal sends 1 \cite[Cor.~5.3 and~5.4]{bloemen96}. Consequently, a terminal can reveal any finite-valued function of its point and of its past observations by virtual divisions; this is called a \emph{virtual exchange} here.

In \cite{sch83}, the achievability of \eqref{eq:rate} is argued by an induction over a sequence of rates, each of which is used to send the Slepian--Wolf bits of the next; van Overveld \cite{vo88} observed that the error probabilities are not controlled in this induction, and he proved, for the 1983 strategy, that block codes with rates arbitrarily close to \eqref{eq:rate} and with vanishing error probabilities exist. According to \cite{msb95} and \cite[Sec.~5.6.2]{bloemen96}, his dissertation \cite{vo91} extends the proof to general bootstrapping strategies; \cite[Sec.~6.4.3]{meeuwissen98} likewise notes that his results can be used to prove that the rates of the 1995 strategy are operationally achievable. These proofs use the Slepian--Wolf theorem and do not provide actual codes. The 1995 strategy is not of the tree type, so that the fixed-length code construction of \cite[Th.~2.29]{bloemen96} does not apply to it \cite[Sec.~6.3.7]{bloemen96}; for such strategies, \cite[Sec.~2.5.5]{bloemen96} attributes the operational achievability of the rate to an unpublished result.

The strategies of Section~\ref{sec:lower} are built from the same two elements, real divisions and virtual exchanges, but they are not covered by \cite{vo88}, and \cite{vo91} was not available for this paper. The statement that is used is therefore formulated and proved here. A \emph{protocol} consists of two independent random variables $U_1$ and $U_2$ with finite alphabets, the private variables of the two terminals, and of a finite sequence of steps, each of which is real or virtual. In a real step, each terminal sends a binary input, and both observe the product of the two inputs. In a virtual step, each terminal reveals a symbol to the other. The input or the symbol of terminal $k$ at step $j$ is a function of $V_{kj}=(U_k,O_{k1},\dots,O_{k,j-1})$, where $O_{kj}$ denotes what terminal $k$ observes at step $j$: the output in a real step, and the symbol of the other terminal in a virtual step. A step may be left out, in which case the observations are void; whether it is left out may depend only on what both terminals know in common, namely, the outputs of the earlier real steps and the symbols that both have revealed. Let $N$ be the expected number of real steps that are not left out, and let
\begin{equation*}
I_{\mathrm{r}}^{(k)}=\sum_{j\ \mathrm{real}}H(O_{kj}|V_{kj}),\quad I_{\mathrm{v}}^{(k)}=\sum_{j\ \mathrm{virtual}}H(O_{kj}|V_{kj})
\end{equation*}
be the information that terminal $k$ obtains about the private variable of the other terminal in the real and in the virtual steps; for a real step, $H(O_{kj}|V_{kj})$ is the information that the division transfers to terminal $k$, as in \eqref{eq:info}, and a step that is left out contributes nothing. A protocol is \emph{symmetric} if $H(O_{1j}|V_{1j})=H(O_{2j}|V_{2j})$ for every step $j$; then $I_{\mathrm{r}}^{(1)}=I_{\mathrm{r}}^{(2)}=I_{\mathrm{r}}$ and $I_{\mathrm{v}}^{(1)}=I_{\mathrm{v}}^{(2)}=I_{\mathrm{v}}$.

\begin{proposition}\label{prop:boot}
For every symmetric protocol with $N>0$, the rate pair $(R,R)$ with $R=I_{\mathrm{r}}/N$ belongs to $\mathcal{C}$.
\end{proposition}

The proof is given in Appendix~\ref{app:boot}. It follows the induction of \cite{sch83}; the error probabilities are controlled because each step of the induction passes through the limiting expression \eqref{eq:limit}, which turns a scheme of fixed length with large mutual informations into codes with vanishing error probabilities. Like the proofs cited above, it shows that codes exist and does not construct them. The quantities $N$ and $I_{\mathrm{r}}$ of a protocol are those of \eqref{eq:rate} for one pass of a strategy, so that Proposition~\ref{prop:boot} is the statement that virtual divisions count neither as transmissions nor as information.

\emph{Example (1983 strategy \cite{sch83}):} After an inner division with output 0, a terminal of class $U$ reveals by a virtual exchange whether its point lies in a fraction $s$ of $U$ (subclass $U_{\mathrm{s}}$) or not (subclass $U_{\ell}$). In the latter case the region is a rectangle. Otherwise, one real division follows in which $B$ sends 1 and $U_{\mathrm{s}}$ sends 0; its output separates $(B,B)$ from the two other pairs, and all regions are rectangles again, as in Fig.~\ref{fig:square}(b). From \eqref{eq:info} and \eqref{eq:rate}, with $\bar{a}=1-a$,
\begin{equation}
R_{83}=\frac{a\,h(a)+\bar{a}(\bar{a}+as)\,h\bigl(\bar{a}/(\bar{a}+as)\bigr)}{1+\bar{a}^2+2a\bar{a}s}. \label{eq:r83}
\end{equation}
Its maximum is $0.630555$, at $a=0.69070$ and $s=0.32060$. This agrees with \cite{sch83}, where the strategy is described by $\alpha=a$ and $\gamma=\bar{a}+as$ and the optimum is $R=0.63056$ at $\alpha=0.69070$ and $\gamma=0.53073$, and with \cite[eq.~(5.22)]{bloemen96}, where $\alpha_2=1-s$.

\subsection{Known Outer Bounds}\label{sec:known}
The first improvements on Shannon's outer bound are those of Zhang, Berger, and Schalkwijk \cite{zbs86}. For a TWC with a common output, their main result \cite[Th.~1]{zbs86} states that a rate pair is achievable only if
\begin{align}
R_1&\le\min\{H(X_1|Z_1),\,I(X_1;Y|X_2,Z_2)\},\nonumber\\
R_2&\le\min\{H(X_2|Z_2),\,I(X_2;Y|X_1,Z_1)\}\label{eq:zbs1}
\end{align}
for some joint law of the form $p(z_1,z_2)\,p(x_1|z_1)\allowbreak\,p(x_2|z_2)\allowbreak\,p(y|x_1,x_2)$. In the proof, the auxiliary random variable $Z_k$ stands for the past inputs and outputs of terminal $k$. No bound on the alphabets of $Z_1$ and $Z_2$ is given, and \eqref{eq:zbs1} could therefore not be evaluated. For the equal-rate point of the BMC, \cite{zbs86} reports what restricted alphabets give, namely, $0.63592$ for two letters and $0.6390$ for three and for four letters; each of these numbers is a lower estimate of the value of \eqref{eq:zbs1}. On this basis, it is conjectured there that the value does not exceed $0.64$ and that three letters suffice. Two weaker bounds, each with one auxiliary random variable of bounded alphabet, are derived from \eqref{eq:zbs1} in \cite{zbs86}; their equal-rate points for the BMC are reported as $0.67060$ \cite[Th.~2]{zbs86} and $0.64891$ \cite[Th.~3]{zbs86}.

Hekstra and Willems \cite{hw89} introduced the dependence balance bound and its extension with a parallel channel, whose output $Z$ is unrelated to $Z_1$ and $Z_2$ above: a rate pair is achievable only if
\begin{align}
R_1&\le\min\{I(X_1;Y,Z|X_2,T),\,I(X_1;Y|X_2)\},\nonumber\\
R_2&\le\min\{I(X_2;Y,Z|X_1,T),\,I(X_2;Y|X_1)\}\label{eq:pcdb}
\end{align}
for some joint law of the form
\begin{equation}
p(t,x_1,x_2)\,p(y|x_1,x_2)\,p^+(z|x_1,x_2,y,t)\label{eq:pclaw}
\end{equation}
that satisfies the dependence balance constraint
\begin{equation}
I(X_1;X_2|T)\le I(X_1;X_2|Y,Z,T).\label{eq:db}
\end{equation}
The parallel channel $p^+$ can be chosen freely, and it may depend on $t$ through the conditional input law $p(x_1,x_2|t)$ \cite[Ths.~2 and~3]{hw89}. With $Z=X_1$, \eqref{eq:pcdb}--\eqref{eq:db} become
\begin{align}
R_1&\le\min\{H(X_1|T),\,I(X_1;Y|X_2)\},\nonumber\\
R_2&\le I(X_2;Y|X_1,T)\label{eq:zbs}
\end{align}
for a joint law of the form $p(t)p(x_1|t)p(x_2|t)p(y|x_1,x_2)$, and $Z=X_2$ gives the same region with the roles of the terminals exchanged. These are the two regions whose intersection is the bound of \cite[Th.~3]{zbs86}, as noted in \cite[Cor.~1]{hw89} and \cite{tu07}. As each of them is the mirror image of the other, they have the same equal-rate point, $0.64891$, which is also that of their intersection. For the BMC, Hekstra and Willems chose a parallel channel that is active when the output is 0 and has two outputs then \cite[Table~VI]{hw89}: it tells both terminals that the input pair lies in $\{(0,0),(0,1)\}$ or that it lies in $\{(0,0),(1,0)\}$, and the pair $(0,0)$ is assigned to one of the two sets at random, with a probability that depends on $p(x_1,x_2|t)$. With this channel, the inputs are conditionally independent given $T$, and the equal-rate point of \eqref{eq:pcdb} is $0.64628$ \cite{hw89,tu07}.

The published values were recomputed for this paper. The computation gives $0.648911$ for \eqref{eq:zbs}, $0.646283$ for the bound of \cite{hw89}, and $0.670618$ for \cite[Th.~2]{zbs86}, which is slightly more than the reported $0.67060$; the values of \eqref{eq:zbs1} are the subject of Sections~\ref{sec:upper} and~\ref{sec:eval}.

\section{Lower Bound: Bootstrapping Strategies as a Game}\label{sec:lower}
\subsection{Rims, Classes, and Types}
Inner divisions can be repeated, each on a fresh refinement of the current intervals (a \emph{level}), so that the classes of a terminal at different levels are independent. A level with output 1 leaves a rectangle. When $J$ levels with output 0 have accumulated, the region is a product of $J$ L-shaped regions, which is called a \emph{rim}; for $J=3$, it is the outer rim of \cite{bloemen96} or one of its scaled copies. The $k$th level of a rim uses the fraction $a_k$, so that a rim is preceded, on average, by $1/q_k$ inner divisions with fraction $a_k$, where $q_k=1-a_k^2$. In a block of many message pairs, which bootstrapping requires in any case, the $J$ L-shaped regions of a rim can equally be taken from $J$ different pairs with output 0, which both terminals can identify.

In a rim, the \emph{class} of a terminal is the vector $c\in\{0,1\}^J$ whose $k$th entry is 1 if the terminal sent 1 at level $k$. A class has probability $\pi(c)=\prod_ka_k^{c_k}(1-a_k)^{1-c_k}$, and the class pair $(c,c')$ is possible if and only if $c$ and $c'$ have no 1 in the same position; the possible pairs have total probability $Q=\prod_kq_k$. One more refinement divides each class into \emph{types}: type $\tau$ of class $c(\tau)$ has probability $p(\tau)=\pi(c(\tau))\,\varphi(\tau)$, where the fractions $\varphi(\tau)$ of the types of a class sum to one.

\subsection{Stages and Behavior Tables}
A rim is resolved in $S$ stages. In each stage,
\begin{enumerate}
\item both terminals reveal a flag in $\{0,\dots,K-1\}$ by a virtual exchange;
\item both then reveal, again virtually, whether they participate in the stage;
\item if both participate, one real division takes place.
\end{enumerate}
The flag, the participation bit, and the input of a terminal are functions of its type and of what it has observed in the rim so far, namely, the flags and participation bits of the other terminal and the outputs of the real divisions. After the last stage, the types are exchanged virtually, the region is a rectangle, and the strategy starts anew.

The \emph{behavior table} of a type lists these functions. In one stage, a terminal observes one of $4K$ triples: the flag of the other terminal, its participation bit, and the output, which is 0 if there is no real division. Before stage $s+1$, it has thus seen one of $(4K)^s$ histories. For each history, the table has one flag, one participation bit for each flag of the other terminal, and one input for each flag of the other terminal, to be used if both participate. A table therefore has $(1+2K)\sum_{s=0}^{S-1}(4K)^s$ entries, that is, 365 binary entries for $S=3$ and $K=2$. A strategy is given by the fractions $a_k$, the fractions $\varphi(\tau)$, and one behavior table per type. Both terminals use the same strategy, so that $R_1=R_2$.

\subsection{Rate}\label{sec:rate}
Let $n(\tau,\tau')$ be the number of real divisions that the types $\tau$ and $\tau'$ make in a rim, and let
\begin{equation}
N_{\mathrm{r}}=\sum_{(\tau,\tau')}p(\tau)p(\tau')\,n(\tau,\tau')\label{eq:nr}
\end{equation}
be the expected number of real divisions in a rim, where the sum is over the ordered pairs of types of possible class pairs; the probabilities $p(\tau)p(\tau')$ of these pairs sum to $Q$. For a type $\tau$, let $\mathcal{V}(\tau)$ be the set of its information sets at which it sends 1 in a real division. For $v\in\mathcal{V}(\tau)$, let $m(v)$ be the total probability of the types $\tau'$ that reach $v$ together with $\tau$, and let $m_1(v)$ be the part of $m(v)$ that belongs to the types that send 1 there. By \eqref{eq:info}, the expected information that the real divisions of a rim transfer in one direction is
\begin{equation}
I_{\mathrm{r}}=\sum_{\tau}p(\tau)\sum_{v\in\mathcal{V}(\tau)}m(v)\,h\bigl(m_1(v)/m(v)\bigr).\label{eq:ir}
\end{equation}
With the inner divisions that precede a rim, \eqref{eq:rate} becomes
\begin{equation}
R=\frac{\sum_{k=1}^{J}I_{\mathrm{i}}(a_k)/q_k+I_{\mathrm{r}}/Q}{\sum_{k=1}^{J}1/q_k+N_{\mathrm{r}}/Q}. \label{eq:rimrate}
\end{equation}
For a common fraction $a$, \eqref{eq:rimrate} reads $R=I_{\mathrm{i}}(a)+\sigma\,[\eta-I_{\mathrm{i}}(a)]$, where $\sigma$ is the share of the transmissions that take place in rims and $\eta=I_{\mathrm{r}}/N_{\mathrm{r}}$: the rate exceeds Shannon's inner bound to the extent that rims are frequent and their real divisions efficient.

\emph{Achievability:} Proposition~\ref{prop:boot} applies to these strategies. For an integer $\Lambda\ge1$, consider the following protocol. For each level $k$, inner divisions with the fraction $a_k$ are made, each on new, independent classes of the two terminals, until one of them has the output 0 or $\Lambda$ of them have been made. If every level has obtained an output 0, the L-shaped regions of these $J$ inner divisions form a rim, each terminal takes its type from its private variable according to its class, and the $S$ stages follow. Every step is a real division or a virtual exchange, whether it is made depends only on outputs and on revealed symbols, and the protocol is symmetric because both terminals use the same strategy. Level $k$ takes $(1-a_k^{2\Lambda})/q_k$ inner divisions on average, and a rim is formed with probability $P_\Lambda=\prod_k(1-a_k^{2\Lambda})$. By Proposition~\ref{prop:boot}, the equal-rate point
\begin{equation*}
\frac{\sum_{k}(1-a_k^{2\Lambda})\,I_{\mathrm{i}}(a_k)/q_k+P_\Lambda\,I_{\mathrm{r}}/Q}{\sum_{k}(1-a_k^{2\Lambda})/q_k+P_\Lambda\,N_{\mathrm{r}}/Q}
\end{equation*}
is therefore achievable for every $\Lambda$, with $N_{\mathrm{r}}$ and $I_{\mathrm{r}}$ as in \eqref{eq:nr} and \eqref{eq:ir}. As $\Lambda\to\infty$, it tends to \eqref{eq:rimrate}, and $\mathcal{C}$ is closed; hence, the rate pair $(R,R)$ of \eqref{eq:rimrate} belongs to $\mathcal{C}$ for every strategy of the game.

Two properties serve as checks of an evaluator of \eqref{eq:nr}--\eqref{eq:rimrate}. First, the uncertainty of a terminal about the type of the other, before the first stage minus after the last stage, equals the sum of $I_{\mathrm{r}}$ and the information of the virtual exchanges. Second, no real division transfers more than $0.694242$ bit per direction on average.

\subsection{Known Strategies as Strategies of the Game}
For $J=S=1$ and the types $B$, $U_{\mathrm{s}}$, and $U_{\ell}$, \eqref{eq:rimrate} reduces to \eqref{eq:r83}. The 1995 strategy \cite{msb95,smb95,bloemen96} is a strategy of the game with $J=S=3$, $K=2$, and 41 types. In addition to the divisions of the 1983 strategy at each level, a flag marks a part of every class except $(0,0,0)$, and the pairs in which both terminals raise the flag form a \emph{cut-out} of the rim, in which up to three real divisions of a different kind are made. For this strategy, \eqref{eq:rimrate} reproduces \cite[eq.~(6.41)]{bloemen96}: with the seven parameters of \cite{bloemen96} reoptimized, the evaluator of this paper returns $R=0.630717$ at $a=0.68944$, in agreement with \cite[Table~6.1]{bloemen96} and with \cite[Sec.~6.4.3]{meeuwissen98}, where this strategy is called the extended 1983 strategy. According to \cite[Sec.~6.5]{meeuwissen98}, the rate rises to $0.63077$ when the divisions of the cut-out are replaced by another resolution sequence, which is shown there as a drawing to scale. As the parameters of that sequence are not given, this variant was not reconstructed for this paper, and its rate is quoted as reported.

\subsection{Search by Best Response}\label{sec:search}
Let $\lambda$ be the rate of the current strategy. For fixed $a_k$, a change of the strategy increases \eqref{eq:rimrate} if and only if it increases $\Phi=I_{\mathrm{r}}-\lambda N_{\mathrm{r}}$. Consider a new type of class $c$ with a small probability $\mu$, all other types being fixed. The new type faces a decision problem with perfect recall: its information sets form a tree, and at each of them it chooses a flag, a participation bit, or an input. A choice affects the information that the new type obtains, the number of real divisions in which it takes part, and the information that the existing types obtain about it. A dynamic program over the tree, which is detailed in Appendix~\ref{app:dp}, selects a table that maximizes an estimate of $\partial\Phi/\partial\mu$, in which the third effect, which is not linear in $\mu$, is evaluated at a finite $\mu$.

One round of the search consists of the following steps.
\begin{enumerate}
\item For every class $c$, and for $\mu/\pi(c)=10^{-2}$, $10^{-3}$, and $10^{-4}$, the best response is computed.
\item Each candidate type is given the fraction that maximizes \eqref{eq:rimrate} in a line search, and the candidates are added in the order of their gains as long as each of them still increases the rate.
\item All $\varphi(\tau)$ and $a_k$ are reoptimized jointly by a quasi-Newton method, with a softmax parametrization of the fractions within each class, and types with negligible fractions are removed.
\end{enumerate}
Rounds are repeated until the rate improves by less than $2\times10^{-10}$. Since candidates are accepted on the exact rate, the estimate in the best response affects only which candidates are tried. Every rate reported below was recomputed from the final strategy by a second, independent implementation of \eqref{eq:nr}--\eqref{eq:rimrate}.

The search does not find a cut-out by itself. Started from the 1983 strategy embedded in rims with $J=1,\dots,4$, it finds no improving type, and started from 22 random mixtures of candidate types for $J=3$, it ends at the rate of the 1983 strategy or below. A cut-out pays off only when several classes change their behavior together, which a single best response cannot bring about. The search is therefore started from the 1995 strategy, the best strategy whose parameters are published.

Earlier computer-aided searches concerned discrete strategies, that is, subdivisions of an $M\times M$ square of message pairs. They were made with an interactive program, in which the user proposes the divisions, and it is noted in \cite[Sec.~4.1]{meeuwissen98} that neither branch and bound nor local search had produced strategies. With bootstrapping, the discrete strategies that this approach produced are, with one exception, the 1983 strategy with its parameters on a grid \cite[Sec.~5.4]{meeuwissen98}.

\subsection{Results}
\begin{table}[!t]
\caption{Equal-Rate Points and Bounds for the BMC in Bits per Transmission}
\label{tab:bounds}
\centering
\footnotesize
\begin{tabular}{@{}lc@{}}
\hline
Strategy or bound & $R_1=R_2$\\
\hline
Shannon's inner bound \cite{shannon61} & 0.616949\\
Schalkwijk, 1982 \cite{sch82} & 0.61914\\
Schalkwijk, 1983 \cite{sch83} & 0.630555\\
Meeuwissen \emph{et al.}, 1995 \cite{msb95,smb95,bloemen96} & 0.630717\\
Meeuwissen, 1998 \cite[Sec.~6.5]{meeuwissen98} & 0.63077\\
1995 behavior tables, free type fractions & 0.630789\\
New strategy, common $a$ & 0.631165\\
New strategy, level-dependent $a_k$ & 0.631169\\
Bound of \cite[Th.~1]{zbs86}, evaluated here (Corollary~\ref{cor:main}) & 0.6391\\
Hekstra--Willems upper bound \cite{hw89} & 0.646283\\
Bound of \cite[Th.~3]{zbs86} & 0.648911\\
Bound of \cite[Th.~2]{zbs86} & 0.670618\\
Shannon's outer bound \cite{shannon61} & 0.694242\\
\hline
\multicolumn{2}{@{}p{0.9\columnwidth}@{}}{\rule{0pt}{2.4ex}The value of \cite{sch82} is quoted from \cite{sch83}, in agreement with \cite[Table~3.1]{meeuwissen98}, and that of \cite[Sec.~6.5]{meeuwissen98} is quoted as reported there. The other values from the literature were recomputed for this paper; they agree with the published values, except that $0.67060$ is reported for \cite[Th.~2]{zbs86}. Rates of strategies are rounded to the nearest digit, and the value of \cite[Th.~1]{zbs86} is rounded up.}
\end{tabular}
\end{table}

\begin{table}[!t]
\caption{Comparison of the 1995 Strategy and the New Strategies}
\label{tab:stats}
\centering
\footnotesize
\begin{tabular}{@{}lccc@{}}
\hline
 & 1995 & New, $a$ & New, $a_k$\\
\hline
Number of types & 41 & 55 & 57\\
Inner divisions per rim, $\sum_k1/q_k$ & 5.717800 & 5.737990 & 5.737952\\
Their bits, $\sum_kI_{\mathrm{i}}(a_k)/q_k$ & 3.523503 & 3.536681 & 3.536630\\
Real divisions per rim, $N_{\mathrm{r}}/Q$ & 1.497281 & 1.419029 & 1.420602\\
Their bits, $I_{\mathrm{r}}/Q$ & 1.027171 & 0.980581 & 0.981625\\
Bits per inner division & 0.616234 & 0.616362 & 0.616358\\
Bits per real division, $I_{\mathrm{r}}/N_{\mathrm{r}}$ & 0.686024 & 0.691022 & 0.690993\\
Share of transmissions in rims & 0.2075 & 0.1983 & 0.1984\\
First cut-out division: share of rims & 0.2043 & 0.1747 & 0.1765\\
\quad bits per direction & 0.6550 & 0.6853 & 0.6851\\
Second cut-out division: share of rims & 0.0779 & 0.0726 & 0.0734\\
\quad bits per direction & 0.6736 & 0.6908 & 0.6908\\
Third cut-out division: share of rims & 0.0440 & 0.0170 & 0.0176\\
\quad bits per direction & 0.6928 & 0.6829 & 0.6829\\
$R_1=R_2$ & 0.630717 & 0.631165 & 0.631169\\
\hline
\multicolumn{4}{@{}p{0.95\columnwidth}@{}}{\rule{0pt}{2.4ex}The first four rows after the number of types are the terms of \eqref{eq:rimrate}: the rate is the sum of the two rows of bits divided by the sum of the two numbers of divisions. A share is the fraction of the rims in which the division takes place. Bits are per direction.}
\end{tabular}
\end{table}

\begin{table}[!t]
\caption{Fraction of Each Class That Raises the Flag and Its Role in the First Cut-Out Division: 1995 Strategy/New Strategy With Common $a$}
\label{tab:roles}
\centering
\footnotesize
\setlength{\tabcolsep}{4pt}
\begin{tabular}{@{}ccccc@{}}
\hline
Class & Flag & Sends 1 & Sends 0 & Stays out\\
\hline
$(1,0,0)$ & 0.681/0.698 & 0.681/0.698 & 0/0 & 0/0\\
$(0,1,0)$ & 0.681/0.699 & 0.681/0.699 & 0/0 & 0/0\\
$(1,1,0)$ & 0.898/0.890 & 0/0 & 0.439/0.447 & 0.459/0.443\\
$(0,0,1)$ & 0.457/0.466 & 0.457/0.466 & 0/0 & 0/0\\
$(1,0,1)$ & 0.827/0.829 & 0.123/0.034 & 0.704/0.397 & 0/0.399\\
$(0,1,1)$ & 0.827/0.830 & 0/0 & 0.367/0.373 & 0.460/0.456\\
$(1,1,1)$ & 0.945/0.945 & 0/0 & 0.286/0.285 & 0.659/0.660\\
\hline
\multicolumn{5}{@{}p{0.95\columnwidth}@{}}{\rule{0pt}{2.4ex}Class $(0,0,0)$ never raises the flag. The role is that of a flagged terminal when the other terminal also raises the flag.}
\end{tabular}
\end{table}

Table~\ref{tab:bounds} lists the equal-rate points. With the behavior tables of the 1995 strategy and free type fractions, the rate rises from $0.630717$ to $0.630789$. The search then adds 14 types and reaches $0.631165$ with a common fraction $a=0.690774$. With one fraction per level, $(a_1,a_2,a_3)=(0.691881,0.691223,0.689197)$, and two more types, the rate is $0.631169$ ($0.6311688$ before rounding). It exceeds the rate of the 1995 strategy by $0.00045$ and the value $0.63077$ reported in \cite{meeuwissen98} by $0.00040$; for comparison, the reported rates rose from $0.63056$ to $0.63077$, that is, by $0.00021$, between 1983 and 1998. For the four strategies of Table~\ref{tab:bounds} with $J=3$, the entropy identity of Section~\ref{sec:rate} holds to within $10^{-15}$, and the most efficient real division transfers $0.694159$ bit per direction. The rates of these four strategies were also enclosed in interval arithmetic, with the numbers of the supplementary file taken as exact decimals and the fractions of the types of each class divided by their sum: the rate of the strategy with level-dependent fractions lies between $0.631168803770$ and $0.631168803771$, and the three other rates of Table~\ref{tab:bounds} are confirmed to all digits shown.

The structure of the 1995 strategy is preserved; what changes is who takes part in the cut-out (Tables~\ref{tab:stats} and~\ref{tab:roles}). The largest single gain, $0.0002$, comes from a new type of class $(1,0,1)$ that raises the flag but stays out of the first cut-out division. In the 1995 strategy, the flagged part of this class, 82.7\%, takes part in that division entirely. In the new strategy, almost half of it stays out, and for all other classes the fractions of Table~\ref{tab:roles} change by less than 0.02. As a result, the first cut-out division involves fewer pairs, but its inputs are better balanced: it transfers $0.6853$ instead of $0.6550$ bit per direction, and the second one $0.6908$ instead of $0.6736$, against the maximum of $0.694242$. Overall, a rim is resolved with fewer real divisions, each of which is more efficient, and the fraction $a$ moves toward the maximizer of $I_{\mathrm{i}}$. In the decomposition of Section~\ref{sec:rate}, $I_{\mathrm{i}}(a)$ contributes $0.00013$ to the gain of $0.00045$ over the 1995 strategy, and $\sigma\,[\eta-I_{\mathrm{i}}(a)]$ contributes $0.00032$.

The optimum is stable. No improving type was found when up to four flag values, up to three kinds of participation, or a fourth stage were allowed, and none of 395 random perturbations of the type fractions, each followed by reoptimization, led to a rate higher by more than $10^{-9}$.

Rims with four levels did not help. Four designs were optimized for $J=4$: the 1995 cut-out or the new strategy on three of the four levels, with the fourth level resolved as in \cite{sch83} ($0.630937$ and $0.631014$), and cut-outs on two or on all four triples of levels ($0.630909$ and $0.630927$). A cut-out occupies three levels, and the remaining level dilutes its gain.

\section{Upper Bound: Traces and Biases}\label{sec:upper}
This section rederives the bound \eqref{eq:zbs1} for the BMC, with conditional input probabilities in the place of the auxiliary random variables. The main steps are those of the proof in \cite{zbs86}: Fano's inequality, the past of each terminal as its auxiliary random variable, and the product form of the joint law of these variables and the inputs. The derivation is given in full, because it yields the bound in the form that Section~\ref{sec:eval} evaluates, and because the identities of Lemma~\ref{lem:two} are used again in Section~\ref{sec:compare}.

The converse is stated for the codes of Section~\ref{sec:model}. Lemmas~\ref{lem:rect} and~\ref{lem:two} below use only the independence of $W_1$ and $W_2$; they therefore also cover randomized encoders, whose private randomness can be included in $W_k$.

\subsection{Traces and Biases}
The \emph{trace} of terminal $k$ before time $i$ is $S_{ki}=(X_k^{i-1},Y^{i-1})$, and its \emph{bias} is
\begin{equation}
\rho_{ki}=\Pr\{X_{ki}=1\mid S_{ki}\},\label{eq:bias}
\end{equation}
a random variable that is a function of $S_{ki}$. Neither terminal knows the bias $\rho_{1i}$ in general: terminal~1 knows $W_1$ and hence $X_{1i}$ itself, and terminal~2 does not know $X_1^{i-1}$.

\begin{lemma}\label{lem:rect}
For every code and every $i$, the following hold.
\begin{enumerate}
\item Given $(S_{1i},S_{2i})$, the messages $W_1$ and $W_2$ are independent, and the conditional law of $W_1$ equals its conditional law given $S_{1i}$.
\item Given $S_{2i}$, the messages $W_1$ and $W_2$ are independent.
\end{enumerate}
Consequently, $X_{1i}$ and $X_{2i}$ are independent given $S_{2i}$, and
\begin{align}
\Pr\{X_{1i}=1\mid S_{1i},S_{2i}\}&=\rho_{1i},\label{eq:r1}\\
\Pr\{X_{1i}=1\mid S_{2i}\}&=\E[\rho_{1i}\mid S_{2i}].\label{eq:r2}
\end{align}
The same statements hold with the roles of the terminals exchanged.
\end{lemma}
\begin{IEEEproof}
Fix a value $(x_1^{i-1},x_2^{i-1})$ of the two input sequences, and let $y_j=x_{1j}x_{2j}$. The message pairs $(w_1,w_2)$ that produce it form the product set $\mathcal{A}_1\times\mathcal{A}_2$, where $\mathcal{A}_k=\{w_k:f_{kj}(w_k,y^{j-1})=x_{kj}$ for all $j<i\}$ depends on $(x_k^{i-1},y^{i-1})$ only. The pairs that produce the trace $(x_1^{i-1},y^{i-1})$ of terminal~1 form $\mathcal{A}_1\times\mathcal{B}_2$, where $\mathcal{B}_2=\{w_2:x_{1j}f_{2j}(w_2,y^{j-1})=y_j$ for all $j<i\}$, and those that produce the trace of terminal~2 form $\mathcal{B}_1\times\mathcal{A}_2$, with $\mathcal{B}_1$ defined likewise. Independent random variables remain independent when they are conditioned on a product set, and the conditional law of each is its law restricted to its factor. This proves both items; in particular, the factor of $W_1$ is $\mathcal{A}_1$ with and without the knowledge of $x_2^{i-1}$. As $X_{ki}$ is a function of $(W_k,Y^{i-1})$, the inputs are independent given $S_{2i}$, and \eqref{eq:r1} holds; \eqref{eq:r2} follows from \eqref{eq:r1} by taking the conditional expectation given $S_{2i}$.
\end{IEEEproof}

\begin{lemma}\label{lem:two}
For every code,
\begin{align}
I(W_1;Y^n|W_2)&\le\sum_{i=1}^n\E\,h(\rho_{1i}),\label{eq:f}\\
I(W_1;Y^n|W_2)&=\sum_{i=1}^n\E\bigl[\rho_{2i}\,h\bigl(\E[\rho_{1i}\mid S_{2i}]\bigr)\bigr],\label{eq:g}
\end{align}
and the same holds with the roles of the terminals exchanged.
\end{lemma}
\begin{IEEEproof}
For \eqref{eq:f},
\begin{align}
I(W_1;Y^n|W_2)&\le I(W_1;X_1^n,Y^n|W_2)\nonumber\\
&=\sum_{i=1}^nH(X_{1i},Y_i|W_2,X_1^{i-1},Y^{i-1})\nonumber\\
&=\sum_{i=1}^nH(X_{1i}|W_2,X_1^{i-1},Y^{i-1})\nonumber\\
&\le\sum_{i=1}^nH(X_{1i}|S_{1i}),\nonumber
\end{align}
where the first equality holds because $(X_{1i},Y_i)$ is a function of $(W_1,W_2)$, and the second because $Y_i=X_{1i}X_{2i}$ and $X_{2i}$ is a function of $(W_2,Y^{i-1})$. By \eqref{eq:bias}, $H(X_{1i}|S_{1i})=\E\,h(\rho_{1i})$.

For \eqref{eq:g}, as $Y^n$ is a function of $(W_1,W_2)$,
\begin{equation}
I(W_1;Y^n|W_2)=\sum_{i=1}^nH(Y_i|W_2,Y^{i-1}).\label{eq:chain}
\end{equation}
Fix a value $(w_2,y^{i-1})$ of $(W_2,Y^{i-1})$; it determines the trace $s_2$ of terminal~2 and its input $x_{2i}$. If $x_{2i}=0$, the output is 0. If $x_{2i}=1$, the output equals $X_{1i}$, which is a function of $(W_1,y^{i-1})$. By item~2) of Lemma~\ref{lem:rect}, the conditional law of $W_1$ given $(w_2,y^{i-1})$ is its conditional law given $s_2$, so that, by \eqref{eq:r2}, $X_{1i}$ equals 1 with probability $\E[\rho_{1i}|S_{2i}=s_2]$. Hence,
\begin{align}
H(Y_i|W_2,Y^{i-1})&=\E\bigl[X_{2i}\,h\bigl(\E[\rho_{1i}\mid S_{2i}]\bigr)\bigr]\nonumber\\
&=\E\bigl[\rho_{2i}\,h\bigl(\E[\rho_{1i}\mid S_{2i}]\bigr)\bigr],\nonumber
\end{align}
because $\E[X_{2i}|S_{2i}]=\rho_{2i}$. With \eqref{eq:chain}, this is \eqref{eq:g}.
\end{IEEEproof}

The right side of \eqref{eq:f} is the new randomness that terminal~1 generates beyond its trace, and that of \eqref{eq:g} is the uncertainty of terminal~2 about the outputs.

\emph{Remark 1 (Exact expression):} The biases, as functions of the traces, are the free variables of the fixed-length strategies that are optimized in \cite{kort97}; a terminal has $(3^n-1)/2$ traces in $n$ transmissions, because an entry $(x_{kj},y_j)$ of a trace is $(0,0)$, $(1,0)$, or $(1,1)$. Conversely, any two functions from the traces to $[0,1]$ are the biases of some pair of encoders with independent messages: it suffices that the message of terminal $k$ consist of $n$ independent components, the $i$th of which decides $X_{ki}$ with the prescribed bias. By \eqref{eq:limit} and \eqref{eq:g}, the capacity region of the BMC is therefore the closure of the set of rate pairs $(R_1,R_2)$ with
\begin{align}
R_1&\le\frac{1}{n}\sum_{i=1}^n\E\bigl[\rho_{2i}\,h\bigl(\E[\rho_{1i}\mid S_{2i}]\bigr)\bigr],\nonumber\\
R_2&\le\frac{1}{n}\sum_{i=1}^n\E\bigl[\rho_{1i}\,h\bigl(\E[\rho_{2i}\mid S_{1i}]\bigr)\bigr]\label{eq:exact}
\end{align}
for some $n$ and some bias functions. This is, written for the BMC, the characterization of the capacity region of TWCs with a common output by directed information that is quoted in \cite[Th.~1]{sabag18}. The inequality \eqref{eq:f} adds nothing to \eqref{eq:exact}, but it becomes essential as soon as \eqref{eq:exact} is relaxed.

\subsection{Outer Bound}
For a probability measure $m$ on the unit square $[0,1]^2$ and a pair $(\rho_1,\rho_2)$ with law $m$, let
\begin{align}
F_k(m)&=\E\,h(\rho_k),\quad k\in\{1,2\},\label{eq:F}\\
G_1(m)&=\E\bigl[\rho_1\,h\bigl(\E[\rho_2\mid\rho_1]\bigr)\bigr],\label{eq:G1}\\
G_2(m)&=\E\bigl[\rho_2\,h\bigl(\E[\rho_1\mid\rho_2]\bigr)\bigr].\label{eq:G2}
\end{align}
The functionals $F_1$ and $F_2$ are linear in $m$.

\begin{lemma}\label{lem:jensen}
Let $(\rho_1,\rho_2)$ have law $m$, and let $S$ be a random variable of which $\rho_2$ is a function. Then
\begin{equation}
\E\bigl[\rho_2\,h\bigl(\E[\rho_1\mid S]\bigr)\bigr]\le G_2(m).\label{eq:jensen}
\end{equation}
In particular, $G_2$ is concave in $m$. The same holds for $G_1$, with the indices exchanged.
\end{lemma}
\begin{IEEEproof}
As $\rho_2$ is a function of $S$, the tower property of conditional expectations gives $\E[\rho_1|\rho_2]=\E[\E[\rho_1|S]\,|\,\rho_2]$, and Jensen's inequality for the concave function $h$ gives
\begin{equation*}
\E\bigl[h\bigl(\E[\rho_1\mid S]\bigr)\bigm|\rho_2\bigr]\le h\bigl(\E[\rho_1\mid\rho_2]\bigr).
\end{equation*}
Multiplying by $\rho_2$ and taking the expectation gives \eqref{eq:jensen}. For the concavity, let $m=\sum_qw_qm_q$ be a mixture, let $Q$ take the value $q$ with probability $w_q$, let $(\rho_1,\rho_2)$ have the law $m_q$ given $Q=q$, and apply \eqref{eq:jensen} with $S=(Q,\rho_2)$: its left side is $\sum_qw_qG_2(m_q)$.
\end{IEEEproof}

\begin{theorem}[{[\citen{zbs86}, Th.~1], in terms of biases}]\label{thm:main}
For a probability measure $m$ on $[0,1]^2$, let
\begin{multline}
\mathcal{R}(m)=\bigl\{(R_1,R_2):0\le R_1\le\min[F_1(m),G_2(m)],\\
0\le R_2\le\min[F_2(m),G_1(m)]\bigr\}.\label{eq:region}
\end{multline}
The capacity region $\mathcal{C}$ of the BMC is contained in the closure of $\bigcup_m\mathcal{R}(m)$. In particular,
\begin{equation}
R^*\le B=\sup_m\min\{F_1(m),F_2(m),G_1(m),G_2(m)\}.\label{eq:B}
\end{equation}
\end{theorem}
\begin{IEEEproof}
Let $(R_1,R_2)$ be achievable, and consider a code as in Section~\ref{sec:model}. By Fano's inequality, $(1-\epsilon)\log_2M_1\le I(W_1;Y^n|W_2)+1$, so that $(1-\epsilon)R_1-1/n\le\frac{1}{n}I(W_1;Y^n|W_2)$. Let $m_i$ be the law of $(\rho_{1i},\rho_{2i})$, and let $m=\frac{1}{n}\sum_{i=1}^nm_i$. By \eqref{eq:f} and the linearity of $F_1$, $\frac{1}{n}I(W_1;Y^n|W_2)\le F_1(m)$. By \eqref{eq:g}, by Lemma~\ref{lem:jensen} with $S=S_{2i}$, and by the concavity of $G_2$,
\begin{equation*}
\frac{1}{n}I(W_1;Y^n|W_2)\le\frac{1}{n}\sum_{i=1}^nG_2(m_i)\le G_2(m).
\end{equation*}
Hence, $(1-\epsilon)R_1-1/n\le\min[F_1(m),G_2(m)]$, and, in the same way, $(1-\epsilon)R_2-1/n\le\min[F_2(m),G_1(m)]$. As $\epsilon$ is arbitrary and $n$ can be taken arbitrarily large, $(R_1,R_2)$ lies in the closure of $\bigcup_m\mathcal{R}(m)$, and so does every point of $\mathcal{C}$. Every point of $\bigcup_m\mathcal{R}(m)$ satisfies $\min\{R_1,R_2\}\le B$, and so does every point of its closure, which gives \eqref{eq:B}.
\end{IEEEproof}

By Lemma~\ref{lem:jensen}, the union $\bigcup_m\mathcal{R}(m)$ is convex, and \eqref{eq:B} is the maximization of a concave functional over a convex set. Theorem~\ref{thm:main} relaxes the exact expression \eqref{eq:exact} in two steps: Jensen's inequality replaces the conditioning on the trace $S_{2i}$ by the conditioning on the bias $\rho_{2i}$, and the joint law of the two biases is freed from the dynamics of the code, with \eqref{eq:f} as the only link between what a terminal generates and what the other terminal receives.

\emph{Remark 2 (Relation to \cite[Th.~1]{zbs86}):} For the BMC, the regions $\mathcal{R}(m)$ and the regions \eqref{eq:zbs1} have the same union. Let $(Z_1,Z_2,X_1,X_2)$ have a joint law of the form $p(z_1,z_2)p(x_1|z_1)p(x_2|z_2)$, and let $Y=X_1X_2$. If $Z_k=\rho_k$ and $(\rho_1,\rho_2)$ has law $m$, then \eqref{eq:zbs1} is $\mathcal{R}(m)$, because $H(X_1|Z_1)=F_1(m)$ and $I(X_1;Y|X_2,Z_2)=H(Y|X_2,Z_2)=G_2(m)$. Conversely, for arbitrary $(Z_1,Z_2)$, Lemma~\ref{lem:jensen} with $S=Z_2$ shows that \eqref{eq:zbs1} is contained in $\mathcal{R}(m)$, where $m$ is the law of the pair $\rho_k=\Pr\{X_k=1|Z_k\}$. Hence, the alphabets of the auxiliary random variables play no role: both variables can be taken in the unit interval, and alphabets of $K$ letters correspond to the laws $m$ under which each bias takes at most $K$ values. The proof of Theorem~\ref{thm:main} gives \eqref{eq:zbs1} directly, with $Z_k=(S_{kQ},Q)$ for a time-sharing variable $Q$ that is uniform on $\{1,\dots,n\}$; in \cite{zbs86}, too, the auxiliary random variables are the traces. What the passage to biases adds is that \eqref{eq:B} is the maximization of a concave functional over a convex set of measures, to which duality applies whether or not the supremum is attained with finitely many letters (Section~\ref{sec:eval}). It is specific to binary inputs; for larger input alphabets, the conditional input laws take the place of the biases.

\emph{Remark 3 (Weaker bounds):} Let $T=Z_1$. Dropping the constraint $R_2\le H(X_2|Z_2)$ and weakening $I(X_1;Y|X_2,Z_2)$ to $I(X_1;Y|X_2)$ in \eqref{eq:zbs1} gives \eqref{eq:zbs}, and the same steps with the roles of the terminals exchanged give the other region of Section~\ref{sec:known}. The region of Theorem~\ref{thm:main} is therefore contained in the intersection of the two, that is, in the bound of \cite[Th.~3]{zbs86}, whose equal-rate point is $0.64891$. Its relation to the region of \cite{hw89} is not known; at the equal-rate point, it is smaller (Section~\ref{sec:eval}).

\section{Evaluation of the Upper Bound}\label{sec:eval}
The maximization in \eqref{eq:B} is over an infinite-dimensional set, and a law $m$ with finitely many atoms gives only a lower value of $B$; this is why the computations with small alphabets in \cite{zbs86} could not settle the value of the bound. An upper bound on $B$ that holds for all $m$ is obtained from the dual side.

\subsection{Certificates}
Let $\ell(y,c)=-y\log_2c-(1-y)\log_2(1-c)$ for $y\in[0,1]$ and $c\in(0,1)$. By Gibbs' inequality, $h(y)\le\ell(y,c)$, with equality if and only if $c=y$.

\begin{proposition}\label{prop:dual}
For every $\alpha\in[0,1]$ and all measurable functions $c_1,c_2:[0,1]\to(0,1)$,
\begin{equation}
B\le\sup_{(x,y)\in[0,1]^2}\Psi(x,y),\label{eq:dual}
\end{equation}
where
\begin{multline}
\Psi(x,y)=\frac{\alpha}{2}\bigl[h(x)+h(y)\bigr]\\
+\frac{1-\alpha}{2}\bigl[x\,\ell(y,c_1(x))+y\,\ell(x,c_2(y))\bigr].\label{eq:psi}
\end{multline}
\end{proposition}
\begin{IEEEproof}
For every $m$, the minimum in \eqref{eq:B} is at most $\frac{\alpha}{2}[F_1(m)+F_2(m)]+\frac{1-\alpha}{2}[G_1(m)+G_2(m)]$. By Gibbs' inequality, and because $\ell$ is affine in its first argument,
\begin{equation*}
G_1(m)\le\E\bigl[\rho_1\,\ell\bigl(\E[\rho_2|\rho_1],c_1(\rho_1)\bigr)\bigr]=\E\bigl[\rho_1\,\ell(\rho_2,c_1(\rho_1))\bigr],
\end{equation*}
and, likewise, $G_2(m)\le\E[\rho_2\,\ell(\rho_1,c_2(\rho_2))]$. The minimum is therefore at most $\E\,\Psi(\rho_1,\rho_2)\le\sup\Psi$.
\end{IEEEproof}

A triple $(\alpha,c_1,c_2)$ is called a \emph{certificate}. Three observations guide the search for a good one. First, in terms of $\theta=\ln[c/(1-c)]$, the function $\ell(y,c)=\log_2(1+e^{\theta})-y\theta/\ln2$ is convex in $\theta$, so that, for fixed $\alpha$, $\sup\Psi$ is a convex functional of the two functions $\theta_k=\ln[c_k/(1-c_k)]$. Second, by symmetry, one may take $c_1=c_2=c$, and then $\Psi(x,y)=\Psi(y,x)$. Third, \eqref{eq:dual} holds with equality for a law $m$ only if $c(x)=\E[\rho_2|\rho_1=x]$ on the support of $m$ and $\Psi$ attains its supremum there.

\subsection{Rigorous Bound on a Certificate}
Let $c_1=c_2=c$, and let $\theta=\ln[c/(1-c)]$ be continuous and piecewise linear with the nodes $0=\xi_0<\xi_1<\dots<\xi_N=1$. Let $\ell_1(\theta)=\log_2(1+e^{-\theta})$ and $\ell_0(\theta)=\log_2(1+e^{\theta})$, so that $\ell(y,c)=y\,\ell_1(\theta)+(1-y)\,\ell_0(\theta)$. A \emph{cell} is a rectangle $D=[\lw{x},\up{x}]\times[\lw{y},\up{y}]$ each of whose sides lies in one interval $[\xi_j,\xi_{j+1}]$.

\begin{proposition}\label{prop:cell}
For a cell $D$,
\begin{multline}
\sup_{D}\Psi\le\frac{\alpha}{2}\bigl[\bar{h}(\lw{x},\up{x})+\bar{h}(\lw{y},\up{y})\bigr]\\
+\frac{1-\alpha}{2}\max\bigl\{X[Y\,\ell_1(\theta_x)+(1-Y)\,\ell_0(\theta_x)]\\
+Y[X\,\ell_1(\theta_y)+(1-X)\,\ell_0(\theta_y)]\bigr\},\label{eq:cell}
\end{multline}
where $\bar{h}(u,v)=\max_{u\le p\le v}h(p)$, and the maximum is over $X\in\{\lw{x},\up{x}\}$, $Y\in\{\lw{y},\up{y}\}$, $\theta_x\in\{\theta(\lw{x}),\theta(\up{x})\}$, and $\theta_y\in\{\theta(\lw{y}),\theta(\up{y})\}$.
\end{proposition}
\begin{IEEEproof}
For $(x,y)\in D$, $\theta(x)$ lies between $\theta(\lw{x})$ and $\theta(\up{x})$, because $\theta$ is linear on $[\lw{x},\up{x}]$. The functions $\ell_1$ and $\ell_0$ are convex, so that $x[y\,\ell_1(\theta)+(1-y)\,\ell_0(\theta)]$ is convex in $\theta$ and is at most the larger of its values at the two candidates for $\theta_x$; the same holds for the term with $\theta(y)$. For fixed $\theta_x$ and $\theta_y$, the expression in braces is affine in $x$ for fixed $y$ and affine in $y$ for fixed $x$, so that its maximum over $D$ is attained at a corner.
\end{IEEEproof}

Proposition~\ref{prop:cell} turns into a branch-and-bound procedure for a threshold $T$. Let $\xi_j=j/N$, and call a cell of the form $[i/(N2^d),(i+1)/(N2^d)]\times[i'/(N2^d),(i'+1)/(N2^d)]$ with integers $i\ge i'$ a \emph{cell of depth $d$}. The cells of depth 0 cover the half $x\ge y$ of the unit square, which suffices because $\Psi(x,y)=\Psi(y,x)$. A cell is accepted if an upper bound on the right side of \eqref{eq:cell} is at most $T$; otherwise, it is replaced by those of its four quarters that are cells of depth $d+1$, which cover its part in $x\ge y$. When no cell is left, the accepted cells cover the half $x\ge y$, and $\sup\Psi\le T$.

\emph{Interval arithmetic:} The certificate is specified by decimal numbers, namely, $\alpha$ and the values of $\theta$ at the nodes, and these numbers are taken as exact. The cells are given by their integer indices, so that no rounding enters the covering argument. The right side of \eqref{eq:cell} is bounded from above with outward rounding, in two independent ways. In the first, every quantity is enclosed in a ball with the library Arb \cite{johansson17}, and a cell is accepted if the upper end of the resulting ball is at most $T$. In the second, the operations are those of the library MPFR \cite{fousse07}, which are correctly rounded in a prescribed direction: the right side of \eqref{eq:cell} is a sum of products of nonnegative quantities, so that upper bounds on $X$, $1-X$, $Y$, $1-Y$, $\ell_1$, $\ell_0$, and $\bar{h}$, combined by operations that are rounded upward, give an upper bound. Both computations use a precision of 64 bits.

\subsection{Numerical Results}
\begin{figure}[!t]
\centering
\includegraphics[width=\figw]{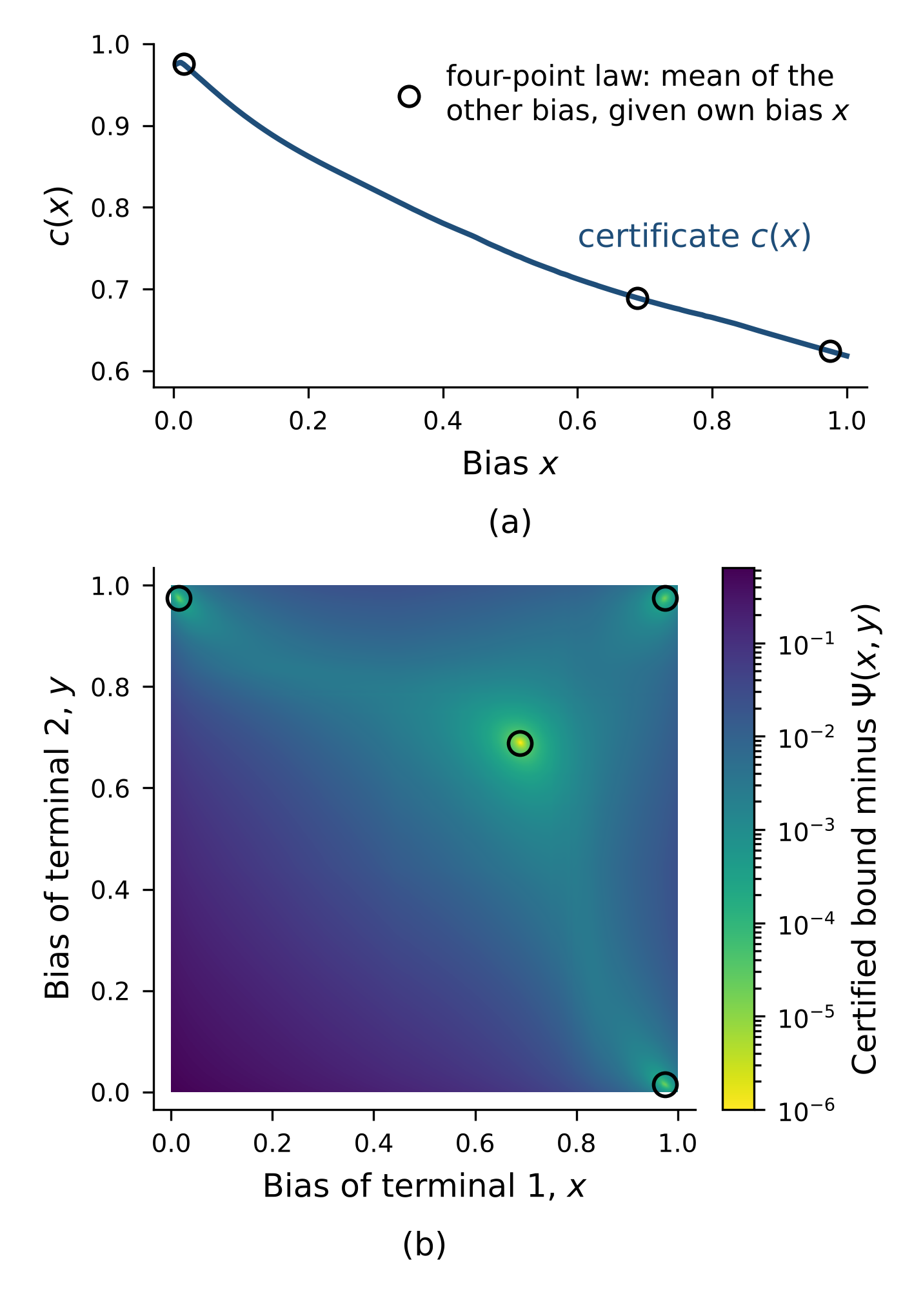}
\caption{Certificate with 201 nodes. (a) Function $c$ and, for the three biases in the support of the four-point law of Table~\ref{tab:law}, the conditional mean of the other bias. (b) Difference between the certified bound $0.6390907$ and $\Psi(x,y)$ on a logarithmic color scale; the circles mark the atoms of the four-point law.}
\label{fig:cert}
\end{figure}

A certificate with $N=200$ was computed by minimizing a smoothed maximum of $\Psi$ over the grid points with a quasi-Newton method, for decreasing values of the smoothing parameter, and with a scalar search over $\alpha$. No property of this search is needed for the validity of what follows. The certificate has $\alpha=0.08233462523756757$, and the supplementary file gives the 201 values of $\theta$ at the nodes with 12 decimals. Its function $c$ is shown in Fig.~\ref{fig:cert}(a); it falls from $0.976$ at $x=0.005$ to $0.618$ at $x=1$, and its value at $x=0$ does not enter $\Psi$.

With the threshold $T=0.6390907$, the two implementations accept and split the same cells: $829\,550$ cells are examined, $626\,879$ of them are accepted, and the smallest have depth 9, that is, the side $1/102\,400\approx9.8\times10^{-6}$. The accepted cells are listed in the supplementary material, and a count in integer arithmetic confirms that they tile the half $x\ge y$ of the unit square. Hence, $\sup\Psi\le0.6390907$. In the same arithmetic, $\Psi\ge0.6390896$ at $x=y=35\,287/51\,200\approx0.689199$, so that this certificate gives no smaller bound. On the primal side, the parameters of the four-point law of Table~\ref{tab:law} are given in the supplementary file and are also taken as exact decimals; for this law, $F_1=F_2$ and $G_1=G_2$ lie between $0.639082780480$ and $0.639082780481$. Together,
\begin{equation}
0.639082\le B\le0.639091,\label{eq:Bnum}
\end{equation}
and Theorem~\ref{thm:main} yields the following.

\begin{corollary}[Computer-assisted]\label{cor:main}
The equal-rate capacity of the BMC satisfies $R^*\le0.6391$ bit per transmission.
\end{corollary}

With respect to the best lower bound in the literature, $0.63077$ \cite{meeuwissen98}, the gap to the upper bound shrinks from $0.01551$ to $0.00832$, that is, by 46\%; with respect to the lower bound $0.631169$ of Section~\ref{sec:lower}, it is $0.00792$.

\emph{Values reported in \cite{zbs86}:} By Remark~2, the value of \eqref{eq:zbs1} at the equal-rate point for auxiliary alphabets of $K$ letters is the supremum in \eqref{eq:B} over the laws under which each bias takes at most $K$ values. For $K=2$, a local search from 400 random starting points returns $0.635920$, at the law with the atoms $(0.2097,0.8526)$, $(0.8526,0.8526)$, and $(0.8526,0.2097)$ of probabilities $0.2369$, $0.5261$, and $0.2369$; the value reported in \cite{zbs86} is $0.63592$. For $K=3$, the same search returns $0.639083$, and the law at which it ends is the four-point law of Table~\ref{tab:law}, under which each bias takes three values; by \eqref{eq:Bnum}, no alphabet gives more than $0.639091$. The value reported in \cite{zbs86} for $K=3$ and for $K=4$ is $0.6390$. The computations of \cite{zbs86} are thus confirmed to within $10^{-4}$, the conjecture that the bound does not exceed $0.64$ is true, and three letters suffice to within $10^{-5}$, as was suspected there.

\begin{table}[!t]
\caption{Four-Point Law That Attains 0.6390828, and the Certificate at Its Atoms}
\label{tab:law}
\centering
\footnotesize
\setlength{\tabcolsep}{4pt}
\begin{tabular}{@{}ccccc@{}}
\hline
Atom $(\rho_1,\rho_2)$ & Probability & $\E[\rho_2|\rho_1]$ & $c(\rho_1)$ & $\Psi(\rho_1,\rho_2)$\\
\hline
$(0.68909,0.68909)$ & 0.65615 & 0.6891 & 0.6891 & 0.6390897\\
$(0.97520,0.97520)$ & 0.15969 & 0.6239 & 0.6239 & 0.6390716\\
$(0.97520,0.01465)$ & 0.09208 & 0.6239 & 0.6239 & 0.6390679\\
$(0.01465,0.97520)$ & 0.09208 & 0.9752 & 0.9751 & 0.6390679\\
\hline
\multicolumn{5}{@{}p{0.95\columnwidth}@{}}{\rule{0pt}{2.4ex}The entries are rounded; with the rounded entries, the smallest of the four functionals is $0.6390820$, and the unrounded law of the certificate file gives $0.6390828$. The functions $c$ and $\Psi$ are those of the certificate with 201 nodes, for which $\sup\Psi\le0.6390907$.}
\end{tabular}
\end{table}

\subsection{Structure of the Extremal Law}
The certificate and the four-point law meet the conditions for equality stated after Proposition~\ref{prop:dual} to within the accuracy of the computation (Table~\ref{tab:law} and Fig.~\ref{fig:cert}): at the three biases in the support, $c$ equals the conditional mean of the other bias, and, at the atoms, $\Psi$ is within $2.3\times10^{-5}$ of the certified bound. On a grid of $2001\times2001$ points, every point at which $\Psi$ is within $10^{-4}$ of the certified bound lies within a distance of $0.041$ of an atom.

The law has a simple reading. With probability $0.656$, both biases equal $0.689$. In such a \emph{fresh} use, a terminal generates $h(0.689)=0.894$ bit of new randomness, of which the other terminal receives $0.689\,h(0.689)=0.616$ bit, as in an inner division. With probability $0.344$, the biases are $0.975$ or $0.015$. In such a \emph{resolution} use, a terminal generates only $0.152$ bit of new randomness on average, but the other terminal receives $0.683$ bit: the input is almost determined by the trace of its sender, and yet it is uncertain to the receiver, because, given its own bias $0.975$, the bias of the other terminal is $0.975$ or $0.015$, with mean $0.624$. Averaged over the two kinds of uses, both limits of Theorem~\ref{thm:main} equal $0.63908$. This is the pattern of the strategies of Sections~\ref{sec:prelim} and~\ref{sec:lower}, in which divisions that leave an L-shaped region alternate with divisions that resolve it; Section~\ref{sec:compare} makes the comparison quantitative.

\subsection{Checks}\label{sec:checks}
The program that accompanies this paper repeats the evaluation and tests the derivation. For 400 random codes with two to eight messages per terminal and two to six transmissions, all quantities in Lemma~\ref{lem:two} and in the proof of Theorem~\ref{thm:main} were computed exactly by enumeration of the message pairs; the identities, which rest on Lemma~\ref{lem:rect}, and the inequalities hold to within $7\times10^{-16}$. A greedy search over 6000 further codes, which changes one entry of an encoding table at a time so as to increase $\frac{1}{n}I(W_1;Y^n|W_2)-\min[F_1(m),G_2(m)]$ or its counterpart for terminal~2, did not exceed $2\times10^{-16}$. The program also recomputes \eqref{eq:Bnum} from the certificate file in floating-point arithmetic, repeats the searches over the laws with two and with three values of each bias, and can search for a new certificate.

Proposition~\ref{prop:cell}, on which the evaluation in interval arithmetic rests, was checked in two ways. First, at $1.6$ million points of $200\,000$ random cells of depths 0 to 14, half of them near the atoms of the four-point law, the value of $\Psi$, enclosed in a ball, never exceeds the bound of the cell. Second, a branch and bound that does not use Proposition~\ref{prop:cell} was run: on each cell, $\Psi$ is evaluated by ball arithmetic alone, with $x$ and $y$ replaced by the sides of the cell and with the maximum of $h$ over each side. This cruder enclosure proves $\sup\Psi\le0.6391$ with $12\,348\,822$ cells of depths up to 10, which gives Corollary~\ref{cor:main} again. A further check of \eqref{eq:Bnum}, which starts from codes with two transmissions and uses neither the certificate nor the four-point law, is described in Section~\ref{sec:potential}.

\section{Comparison of the Two Bounds}\label{sec:compare}
\subsection{Fresh Uses and Resolution Uses}\label{sec:anat}
\begin{figure}[!t]
\centering
\includegraphics[width=\figw]{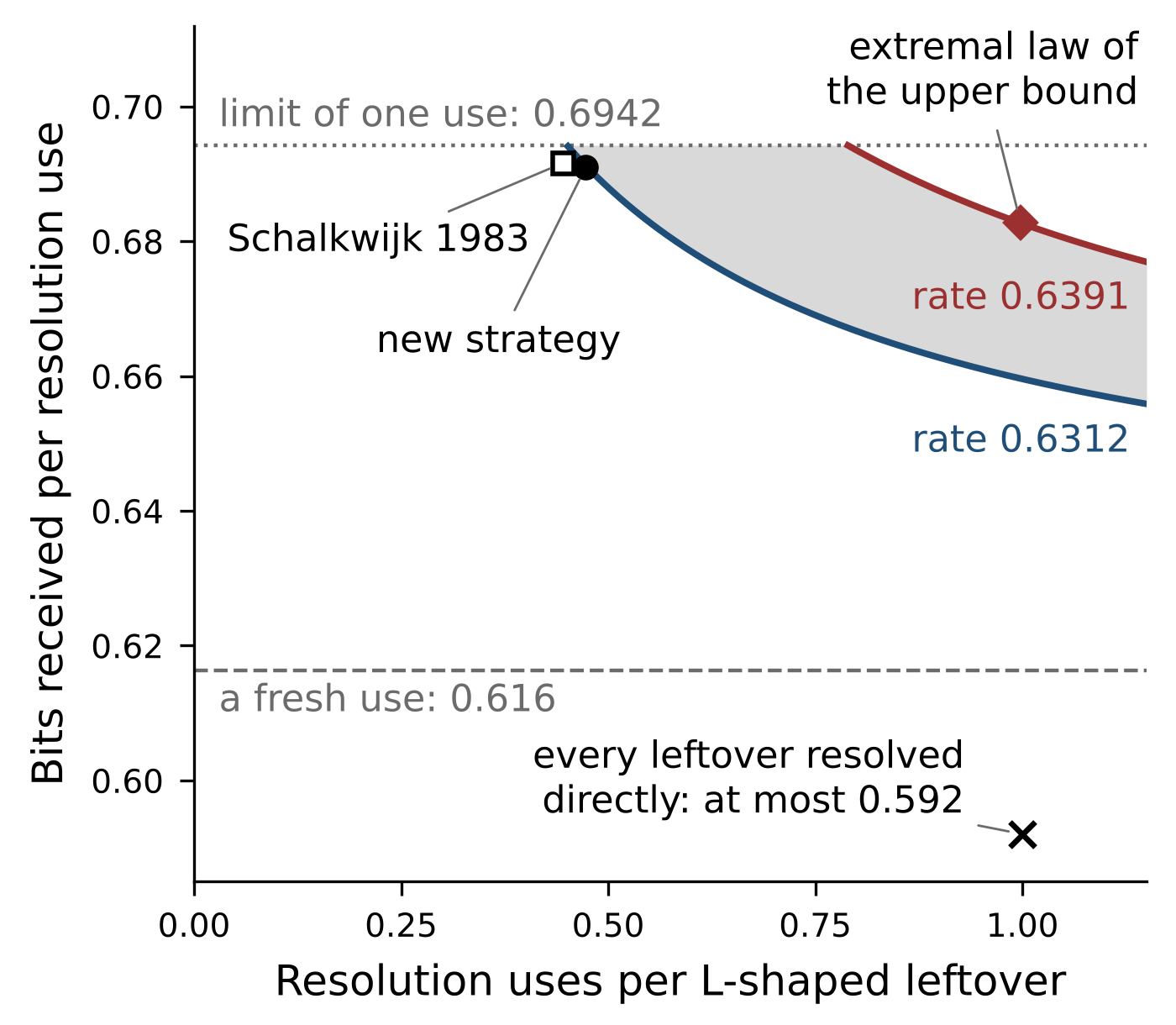}
\caption{Resolution uses per leftover, $x$, and bits received per resolution use, $y$. The curves are the pairs $(x,y)$ for which \eqref{eq:anat} gives, for $a=0.690$, the rate $0.631169$ of the lower bound and the rate $0.639091$ of the upper bound, labeled to four decimals; the shaded region lies between them and below the limit $0.694242$ of one transmission. Square: Schalkwijk's 1983 strategy. Dot: new strategy with a common fraction. Diamond: extremal law of the upper bound. Cross: bound $1/(1+a)$ on the direct resolution of a leftover. The extremal law makes one resolution use per leftover, and the strategies make fewer than half as many.}
\label{fig:anat}
\end{figure}

Both bounds can be described in the same terms. Call a transmission a \emph{fresh} use if it is an inner division with fraction $a$: each terminal receives $I_{\mathrm{i}}(a)=a\,h(a)$ bits, and, with probability $q(a)=1-a^2$, the output is 0 and an L-shaped region is left, which is called a \emph{leftover} here. Suppose that a scheme makes, on average, $x$ further transmissions per leftover, called \emph{resolution} uses, in each of which a terminal receives $y$ bits on average. Per fresh use, it makes $1+q(a)x$ transmissions and transfers $a\,h(a)+q(a)xy$ bits in each direction, so that its rate is
\begin{equation}
R=\frac{a\,h(a)+q(a)\,x\,y}{1+q(a)\,x}.\label{eq:anat}
\end{equation}
For a rim strategy with a common fraction $a$, \eqref{eq:rimrate} is \eqref{eq:anat} with $x=N_{\mathrm{r}}/(JQ)$ and $y=I_{\mathrm{r}}/N_{\mathrm{r}}$. The extremal law of Table~\ref{tab:law} can be read in the same way: its first atom, of probability $p_0$, is a fresh use with $a=0.6891$, and its other atoms are resolution uses, with $x=(1-p_0)/[p_0\,q(a)]$ and with $y$ equal to the mean of $\rho_2\,h(\E[\rho_1|\rho_2])$ over these atoms. Table~\ref{tab:anat} and Fig.~\ref{fig:anat} compare the three schemes.

\begin{table}[!t]
\caption{Fresh Uses and Resolution Uses in Two Strategies and in the Extremal Law of the Upper Bound}
\label{tab:anat}
\centering
\footnotesize
\setlength{\tabcolsep}{2.5pt}
\begin{tabular}{@{}lcccccc@{}}
\hline
Scheme & $a$ & $a\,h(a)$ & $q(a)$ & $x$ & $y$ & $R$ in \eqref{eq:anat}\\
\hline
Schalkwijk, 1983 \cite{sch83} & 0.6907 & 0.6164 & 0.5229 & 0.445 & 0.6916 & 0.630555\\
New strategy, common $a$ & 0.6908 & 0.6164 & 0.5228 & 0.473 & 0.6910 & 0.631165\\
Extremal law (Table~\ref{tab:law}) & 0.6891 & 0.6162 & 0.5252 & 0.998 & 0.6827 & 0.639083\\
\hline
\multicolumn{7}{@{}p{0.97\columnwidth}@{}}{\rule{0pt}{2.4ex}$x$: resolution uses per leftover; $y$: bits received per resolution use.}
\end{tabular}
\end{table}

Four observations follow.
\begin{enumerate}
\item \emph{Break-even:} By \eqref{eq:anat}, resolution uses raise the rate above $a\,h(a)$ only if $y>a\,h(a)$, which is $0.616$ here. When both directions are to receive the same amount, $y$ cannot exceed $0.694242$, the equal-rate point of Shannon's outer bound.
\item \emph{Direct resolution does not pay:} Given the output 0 of a fresh use, a terminal has sent 0 with probability $(1-a)/(1-a^2)=1/(1+a)$, and a terminal that has sent 1 knows the input of the other terminal and has nothing to learn about the leftover. One transmission therefore tells a terminal at most $1/(1+a)$ bits about the inputs of a leftover, that is, $0.592$ bit for $a=0.689$, which is below the break-even value. A resolution use must carry new information as well, or the leftovers must be reshaped before they are resolved.
\item \emph{The known strategies reshape:} In the 1983 strategy and in the strategies of Section~\ref{sec:lower}, virtual exchanges split off parts of the leftovers, so that the remaining real divisions are almost ideal, with $y\approx0.691$. The price is that there are fewer than half as many real resolution divisions as leftovers: $x=0.445$ and $x=0.473$.
\item \emph{The upper bound does not charge for reshaping:} The extremal law has $x=0.998$, that is, one resolution use for every leftover, with $y=0.6827$. Its resolution pairs $(\rho_1,\rho_2)$ are $(0.975,0.975)$, $(0.975,0.015)$, and $(0.015,0.975)$ in the proportions $0.464$, $0.268$, and $0.268$, whereas the three parts of a leftover of a fresh use with $a=0.689$, in which both terminals sent 0 or exactly one of them sent 1, have the proportions $0.184$, $0.408$, and $0.408$. The 1983 strategy reaches the proportions $0.411$, $0.294$, and $0.294$, but only in the fraction $x=0.445$ of the leftovers that its virtual exchange does not split off. Theorem~\ref{thm:main} keeps only the one-step law of the two biases; it does not link the composition of the states that are resolved to the fresh uses that create them.
\end{enumerate}
By \eqref{eq:anat} with $y\le0.694242$ and $a=0.690$, the rate $0.6391$ requires $x\ge0.789$, whereas the rate of the new strategy requires $x\ge0.450$. A scheme of this kind that comes close to the upper bound would thus have to resolve most of its leftovers by transmissions that are almost ideal; conversely, a converse that comes close to the lower bound has to account for the cost of reshaping.

\subsection{A Potential-Function Form of the Upper Bound}\label{sec:potential}
The fourth observation of Section~\ref{sec:anat} can be made precise. Here, the converse is written as an inequality that every transmission of every code has to satisfy. Theorem~\ref{thm:main}, at the equal-rate point, is one particular choice of a function in this inequality, and two states of codes show what this choice does not see.

\emph{Pointwise uncertainties:} For discrete random variables $U$ and $S$, let $P(U|S)$ denote the random variable that takes the value $\Pr\{U=u\mid S=s\}$ when $(U,S)=(u,s)$. For $i\in\{1,\dots,n+1\}$, with $S_{k,n+1}=(X_k^n,Y^n)$, let
\begin{align}
\iota_{2i}&=-\log_2P(S_{1i}|S_{2i}),\nonumber\\
\iota_{1i}&=-\log_2P(S_{2i}|S_{1i})\label{eq:iota}
\end{align}
be the pointwise uncertainties of the terminals about each other's traces. For $i=1$, they are zero, and their expectations are the conditional entropies $H(S_{1i}|S_{2i})$ and $H(S_{2i}|S_{1i})$. As $Y_i$ is a function of the two inputs,
\begin{equation*}
P(S_{1,i+1}|S_{2,i+1})=\frac{P(S_{1i},X_{1i}|S_{2i},X_{2i})}{P(Y_i|S_{2i},X_{2i})}.
\end{equation*}
By Lemma~\ref{lem:rect}, the inputs are independent given the two traces, and the law of each depends on the trace of its sender only, so that the numerator is $P(S_{1i}|S_{2i})\,P(X_{1i}|S_{1i})$; the denominator is 1 if $X_{2i}=0$, and it is $P(X_{1i}|S_{2i})$ if $X_{2i}=1$. Hence,
\begin{multline}
\iota_{2,i+1}=\iota_{2i}-\log_2P(X_{1i}|S_{1i})\\
+X_{2i}\log_2P(X_{1i}|S_{2i}),\label{eq:recur}
\end{multline}
and likewise for $\iota_{1,i+1}$. The uncertainty of terminal~2 grows by the self-information of the input of terminal~1 given the trace of its sender, and, if terminal~2 sends 1, it shrinks by the self-information of that input given the trace of terminal~2.

Given the outputs so far, let
\begin{align}
u_{1i}&=\E\bigl[h(\rho_{1i})\bigm|Y^{i-1}\bigr],\nonumber\\
r_{1i}&=\E\bigl[\rho_{2i}\,h\bigl(\E[\rho_{1i}\mid S_{2i}]\bigr)\bigm|Y^{i-1}\bigr]\label{eq:ur}
\end{align}
be the randomness that terminal~1 generates at time $i$ and the information that terminal~2 receives at time $i$, and let $u_{2i}$ and $r_{2i}$ be defined likewise, with the terminals exchanged. By \eqref{eq:g}, $I(W_1;Y^n|W_2)=\sum_i\E\,r_{1i}$. By \eqref{eq:bias} and \eqref{eq:r2}, the conditional expectation of \eqref{eq:recur} is
\begin{equation}
\E\bigl[\iota_{2,i+1}-\iota_{2i}\bigm|Y^{i-1}\bigr]=u_{1i}-r_{1i}.\label{eq:incr}
\end{equation}
Summed over $i$, and with \eqref{eq:g}, the expectation of \eqref{eq:incr} becomes
\begin{equation}
I(W_1;Y^n|W_2)=\sum_{i=1}^n\E\,h(\rho_{1i})-H(X_1^n|X_2^n,Y^n),\label{eq:slack}
\end{equation}
which identifies the slack of \eqref{eq:f}: it is the uncertainty about the inputs of terminal~1 that is left to terminal~2 at the end.

\emph{States and potentials:} As in Section~\ref{sec:upper}, the encoders of a code may be randomized here. The \emph{state} of a code before time $i$ is the conditional law $\nu_i$ of the pair of traces $(S_{1i},S_{2i})$ given $Y^{i-1}$. It is a function of $Y^{i-1}$, and $\nu_1$ is concentrated on one point. By Lemma~\ref{lem:rect}, the state and the two biases at time $i$, as functions of the traces, determine $u_{ki}$, $r_{ki}$, and the conditional law of $\nu_{i+1}$. A \emph{potential} is a function $V$ that assigns a nonnegative number to every state of every code, and zero to every state that is concentrated on one point.

\begin{proposition}\label{prop:potential}
Let $V$ be a potential, and let $\gamma$ be a number such that, for every code and every $i\in\{1,\dots,n\}$,
\begin{equation}
\frac{r_{1i}+r_{2i}}{2}+\E\bigl[V(\nu_{i+1})\bigm|Y^{i-1}\bigr]-V(\nu_i)\le\gamma\label{eq:bellman}
\end{equation}
with probability one. Then $(R_1+R_2)/2\le\gamma$ for every achievable rate pair $(R_1,R_2)$. In particular, $R^*\le\gamma$.
\end{proposition}
\begin{IEEEproof}
The expectation of \eqref{eq:bellman}, summed over $i$, is
\begin{equation*}
\frac{1}{2}\sum_{i=1}^n\E[r_{1i}+r_{2i}]\le n\gamma+V(\nu_1)-\E\,V(\nu_{n+1})\le n\gamma.
\end{equation*}
By \eqref{eq:g}, the left side is $\frac{1}{2}[I(W_1;Y^n|W_2)+I(W_2;Y^n|W_1)]$. With Fano's inequality, used as in the proof of Theorem~\ref{thm:main}, it follows that $(1-\epsilon)(R_1+R_2)/2-1/n\le\gamma$ for every achievable rate pair, every $\epsilon>0$, and all sufficiently large $n$, which proves the claim.
\end{IEEEproof}

A potential $V$ is said to \emph{certify} the value $\gamma$ if \eqref{eq:bellman} holds. The inequality \eqref{eq:bellman} is the one that the relative value function satisfies in a dynamic program with average reward, in which the state is $\nu_i$, an action is a pair of bias functions, and the reward is $(r_{1i}+r_{2i})/2$. Dynamic programs of this kind, whose state is a conditional law given the outputs, have been solved through their Bellman equations to determine feedback capacities, for instance, that of the trapdoor channel \cite{pcvw08}.

\emph{Shannon potential:} For $\alpha\in[0,1]$, let
\begin{equation}
V_\alpha(\nu)=\frac{\alpha}{2}\bigl[H(S_1|S_2)+H(S_2|S_1)\bigr],\label{eq:shannon}
\end{equation}
where $(S_1,S_2)$ has the law $\nu$; thus, $V_\alpha(\nu_i)$ is the conditional expectation of $\alpha(\iota_{1i}+\iota_{2i})/2$ given $Y^{i-1}$. By \eqref{eq:incr} and its counterpart for $\iota_{1i}$, the left side of \eqref{eq:bellman} is then
\begin{equation}
\frac{1-\alpha}{2}\,(r_{1i}+r_{2i})+\frac{\alpha}{2}\,(u_{1i}+u_{2i}).\label{eq:shpot}
\end{equation}
Let $m$ be the conditional law of $(\rho_{1i},\rho_{2i})$ given $Y^{i-1}$. Then $u_{ki}=F_k(m)$, and, by Lemma~\ref{lem:jensen}, applied to the conditional law given $Y^{i-1}$ with $S=S_{2i}$ and with $S=S_{1i}$, $r_{1i}\le G_2(m)$ and $r_{2i}\le G_1(m)$. By the proof of Proposition~\ref{prop:dual}, \eqref{eq:shpot} is therefore at most $\sup\Psi$ for every certificate $(\alpha,c_1,c_2)$ with this $\alpha$. In other words, a certificate of Section~\ref{sec:eval} is a proof that the potential $V_\alpha$ certifies the value $\sup\Psi$, and Proposition~\ref{prop:potential} gives Corollary~\ref{cor:main} again, without the passage through the time-averaged law of Theorem~\ref{thm:main}. The recursion \eqref{eq:recur}, the identity \eqref{eq:slack}, and the equality of the left side of \eqref{eq:bellman} with \eqref{eq:shpot} were checked on 400 random codes of the kind used in Section~\ref{sec:checks}, by enumeration of the message pairs; they hold to within $10^{-15}$.

\emph{Two states of codes:} Conversely, no Shannon potential certifies a value below $0.639082$, and two transmissions suffice to show it; by Remark~1, both occur in codes. The first is a fresh use: the state is $\nu_1$, and both biases equal $0.68909$. The second is a resolution use: the state is the one after a first transmission in which both biases equal $a'=0.36572$ and the output is 0, which is called the \emph{balanced leftover} below, and the bias is $0.97520$ for a terminal that has sent 0 and $0.01465$ for a terminal that has sent 1. In the resolution use, the pair of biases is $(0.975,0.975)$, $(0.975,0.015)$, or $(0.015,0.975)$ with the probabilities $(1-a')/(1+a')=0.464$, $a'/(1+a')=0.268$, and $0.268$. With the weights $0.65615$ and $0.34385$, the two transmissions therefore make up the four-point law of Table~\ref{tab:law}, and the weighted means of $u_{1i}$, $u_{2i}$, $r_{2i}$, and $r_{1i}$ over them are the values of $F_1$, $F_2$, $G_1$, and $G_2$ for that law, which all equal $0.6390828$. Hence, the weighted mean of \eqref{eq:shpot} is $0.6390828$ for every $\alpha$, and, as \eqref{eq:bellman} has to hold in both transmissions, $\gamma\ge0.639082$. For the $\alpha$ of the certificate, \eqref{eq:shpot} is $0.6390897$ in the fresh use and $0.6390696$ in the resolution use.

The two transmissions are also found without the certificate and without the four-point law. In a linear program with the variables $\alpha$ and $\gamma$, \eqref{eq:shpot} was bounded by $\gamma$ at the states of codes with two transmissions that a local search, started at random codes, finds against the current value of $\alpha$. The program returns $\gamma=0.63908$ and $\alpha/2=0.0412$, in agreement with \eqref{eq:Bnum} and with the value $\alpha/2=0.04117$ of the certificate. For $\alpha/2=0.0412$, \eqref{eq:shpot} is largest, among the first transmissions with equal biases, for the biases $0.6891$, where it is $0.63911$, and it has a local maximum of $0.63903$ in the state after a first transmission with the biases $0.3656$ and with the output 0, for the biases $0.9750$ and $0.0148$.

\emph{What the Shannon potential does not see:} A first transmission ends in the balanced leftover only if its biases are $0.366$, and a terminal then receives only $0.346$ bit; in that transmission, \eqref{eq:shpot} is $0.396$ for the $\alpha$ of the certificate, far below $\gamma$. The leftovers of the fresh use, in contrast, have the proportions $0.184$, $0.408$, and $0.408$ of Section~\ref{sec:anat}, and a code can bring them closer to those of the balanced leftover only by further transmissions, as the strategies of Section~\ref{sec:lower} do. The weighted mean above takes no notice of how a balanced leftover is reached. With a Shannon potential, \eqref{eq:bellman} enforces a single balance over the transmissions of a code, namely, by \eqref{eq:incr}, that the uncertainty that is generated equals the uncertainty that is resolved or left at the end; it does not require that the states that are resolved be the states that are created.

For a general potential $V$, let $v$ be its value at a leftover of the fresh use, and let $\Delta$ be its mean decrease in the resolution use. The fresh use ends in a leftover with the probability $1-0.68909^2$ and in a state that is concentrated on one point otherwise, so that the weighted mean of the left side of \eqref{eq:bellman} over the two transmissions is
\begin{equation*}
0.6390828+0.3446\,v-0.3439\,\Delta.
\end{equation*}
A potential therefore certifies a value below $0.639082$ only if $\Delta$ exceeds $1.002\,v$: it has to lose more in the resolution of a balanced leftover than it assigns to a leftover that a fresh use creates. For the potential $V_\alpha$ of the certificate, the two sides are equal, with $v=0.0436$; its value at the balanced leftover is $0.0571$.

\emph{Other potentials:} Two families of potentials that are able to tell such states apart were examined with linear programs of the same kind. In the first family, $V(\nu_i)=\E[\psi(\iota_{2i},\iota_{1i})|Y^{i-1}]$, where $\psi$ is a nonnegative symmetric function with $\psi(0,0)=0$ that is bilinear on the cells of a grid of step $0.5$ bit and constant beyond 5 bits; apart from this truncation, $V_\alpha$ is the case $\psi(\iota_2,\iota_1)=\alpha(\iota_2+\iota_1)/2$. In the second family, $V(\nu_i)$ is a nonnegative combination of $\E[\iota_{1i}+\iota_{2i}|Y^{i-1}]$, of $-\log_2\E[2^{-s\iota_{2i}-t\iota_{1i}}|Y^{i-1}]$ for 12 pairs $(s,t)$, and of $\log_2\E[2^{s\iota_{2i}+t\iota_{1i}}|Y^{i-1}]$ for six pairs, each made symmetric in the terminals; like $V_\alpha$, these potentials add up over the independent parts of a state, such as the leftovers of a rim. Against codes with two transmissions, the linear programs return $\gamma=0.625$ for the first family and $0.631$ for the second. Against codes with three transmissions, they return $0.633$ and $0.637$, and the second family gives $0.638$ when states that consist of up to three leftovers are added to the codes with two transmissions. For the potential of the first family that is optimal against three transmissions, a code with four transmissions exceeds $\gamma$ in \eqref{eq:bellman} by $0.11$. As the constraints are only those that a local search finds, each of these values is a lower estimate of the smallest value that the family certifies; those below the lower bound of Section~\ref{sec:lower} show only that short codes do not constrain these potentials enough. The estimates increase toward $B$ as the states become richer, and no potential that certifies a value below $B$ was found.

It is not the set of the laws $m$ that is too large in Theorem~\ref{thm:main}: every law with finite support and rational probabilities is the time average of the laws of the biases of a code whose biases are constants. What the proof of Theorem~\ref{thm:main} gives away is the difference between the receptions $r_{ki}$ of a code and the functionals $G_k$ of its time-averaged law. The inequality \eqref{eq:bellman} retains the receptions, and it is in this form that a sharper converse may be sought.

The achievable region of Sabag and Permuter \cite{sabag18} shows the same difference from the other side. Its rate expressions are the terms $I(X_1;Y|X_2,Z_2)$ and $I(X_2;Y|X_1,Z_1)$ of \eqref{eq:zbs1}, but $Z_1$ and $Z_2$ are there the nodes of two graphs that the terminals update with their inputs and the outputs, and their joint law has to be the stationary law of the resulting Markov chain and to satisfy two further Markov conditions. In \eqref{eq:zbs1}, the joint law of $Z_1$ and $Z_2$ is free, and the terms $H(X_k|Z_k)$ are the only price of a favorable law.

\subsection{Remarks on Dependence Balance}
The bound \eqref{eq:pcdb}--\eqref{eq:db} and Theorem~\ref{thm:main} rest on different mechanisms. In \eqref{eq:pcdb}, the parallel channel removes the dependence between the terminals at once, and the information that it reveals is credited to the rates; in Theorem~\ref{thm:main}, nothing is revealed, and \eqref{eq:f} limits how much uncertainty a terminal can have built up. Tandon and Ulukus \cite{tu07} studied which adaptive parallel channels can improve on $0.64628$ in \eqref{eq:pcdb}--\eqref{eq:db}, classifying them by the number of outputs that they have when $Y=0$. They conclude that no channel with two outputs gives a smaller value; their argument is analytical for the channels with $I(X_1;X_2|Y,Z,T)=0$, which leave no dependence, and it relies on a numerical search for the others. For three outputs, they show that the channels with $I(X_1;X_2|Y,Z,T)=0$ give $0.64628$ again, and they leave the remaining channels open.

As a first check of whether the two mechanisms can be combined, the four-point law was split into three parts: its first atom; the atom $(0.975,0.015)$ with half of the atom $(0.975,0.975)$; and the mirror image of the latter part. Within each part, the biases are independent, so that the inputs are conditionally independent given the part, as the parallel channel of \cite{hw89} requires. For this split and that parallel channel, the first term in \eqref{eq:pcdb} evaluates to $0.6524$, which is above $0.6391$; in this simple form, \eqref{eq:pcdb} does not exclude the extremal law. Whether the two mechanisms can be combined into a stronger bound is left open.

\section{Conclusion}\label{sec:concl}
The interval for the equal-rate capacity of the BMC has been narrowed from $[0.63077,0.64628]$ to $[0.631168,0.639091]$. The lower bound comes from a computer search over bootstrapping strategies, formulated as a game on rims. The upper bound is the outer bound that Zhang, Berger, and Schalkwijk gave in 1986 \cite[Th.~1]{zbs86}; its value at the equal-rate point, which they estimated with small auxiliary alphabets and conjectured to be at most $0.64$, has been determined to within $10^{-5}$ with a dual certificate that holds for all alphabets.

Three limitations must be stated. First, the lower bound is a local optimum of a numerical search over a restricted family of strategies; its achievability is established by an existence argument (Proposition~\ref{prop:boot}), which, like those for the strategies of \cite{sch83,msb95,smb95,bloemen96}, provides no explicit codes, and the search needs a hand-designed starting point; the resolution sequence of \cite[Sec.~6.5]{meeuwissen98}, whose parameters are not published, has not been tried as one. Second, the upper bound is as good as \cite[Th.~1]{zbs86} can be at the equal-rate point: with $B\ge0.639082$, that theorem cannot give less. Third, Corollary~\ref{cor:main} is computer-assisted: it rests on the correctness of the interval-arithmetic libraries and of the short programs that call them, which are provided. Moreover, only the equal-rate point of the region of Theorem~\ref{thm:main} has been evaluated; other boundary points require other weights in \eqref{eq:psi}.

Section~\ref{sec:compare} suggests where further progress can come from. On the converse side, Theorem~\ref{thm:main} only balances, on average, the uncertainty that the terminals generate against the uncertainty that they resolve. Its extremal law combines two transmissions that occur in codes, a fresh use and the resolution of a balanced leftover, although fresh uses do not create such leftovers (Section~\ref{sec:potential}). What is missing is a constraint that ties the states that are resolved to the transmissions that create them, that is, in the terms of Proposition~\ref{prop:potential}, a potential that values a leftover according to its composition. On the direct side, finding cut-outs automatically, in particular for more than three levels, is an open problem.

The supplementary material, which is described in Appendix~\ref{app:files}, contains the strategies, the certificate, and the programs that recompute the numbers of this paper.

\appendices
\section{Proof of Proposition~\ref{prop:boot}}\label{app:boot}
Let $r^*=\max\{r:(r,r)\in\mathcal{C}\}$; the maximum exists because $\mathcal{C}$ is closed and bounded, and $r^*\ge1/2$ by time sharing between the two schemes in which one of the terminals sends 1 throughout. Consider a symmetric protocol with $N>0$ and with $L$ steps, and let
\begin{equation}
g(r)=\frac{I_{\mathrm{r}}+I_{\mathrm{v}}}{N+I_{\mathrm{v}}/r}.\label{eq:gmap}
\end{equation}
It is shown below that
\begin{equation}
(r,r)\in\mathcal{C}\ \text{and}\ r>0\quad\text{imply}\quad(g(r),g(r))\in\mathcal{C}.\label{eq:step}
\end{equation}
As $g(r)-r=r\,(I_{\mathrm{r}}-rN)/(rN+I_{\mathrm{v}})$ is positive for $0<r<I_{\mathrm{r}}/N$, \eqref{eq:step} with $r=r^*$ shows that $r^*\ge I_{\mathrm{r}}/N$, and the proposition follows, because $\mathcal{C}$ is convex and contains the origin.

\emph{Scheme:} Let $(r,r)\in\mathcal{C}$ with $r>0$, and fix $\delta\in(0,r)$, $\epsilon>0$, and an integer $m$. The scheme operates on $m$ independent copies of the private variables: terminal $k$ has $W_k=(U_k^{(1)},\dots,U_k^{(m)})$, so that $W_1$ and $W_2$ are independent. The \emph{ideal run} applies the protocol to each of the $m$ copies, with the symbols of the virtual steps handed over at no cost; its observations $O_{kj}^{(i)}$ and the variables $V_{kj}^{(i)}$ are functions of $(W_1,W_2)$, and they are independent and identically distributed over the copies $i$. The scheme imitates the ideal run step by step, and each terminal keeps an estimate of its observations in the ideal run.

For a real step $j$, let $p_j$ be the probability that the step is not left out, so that $N=\sum_jp_j$. The scheme spends $m_j=\lceil m(p_j+\delta)\rceil$ transmissions on it. Each terminal determines from its estimates the copies in which the step is not left out, and it sends its inputs for the first $m_j$ of these copies, in increasing order of $i$, followed by zeros; the outputs are its new observations.

For a virtual step $j$, let $\eta_j=H(O_{1j}|V_{1j})=H(O_{2j}|V_{2j})$, so that $I_{\mathrm{v}}=\sum_j\eta_j$, and let $M_j=2^{\lceil m(\eta_j+\delta)\rceil}$. By the Slepian--Wolf theorem \cite{sw73}, for all sufficiently large $m$, there are a mapping of the $m$ symbols of terminal~1 to an index $B_1\in\{1,\dots,M_j\}$ and a decoder that recovers these symbols from $B_1$ and $(V_{2j}^{(i)})_{i}$ with probability at least $1-\epsilon$ in the ideal run; the same holds with the terminals exchanged, with an index $B_2$. The two indices are exchanged by a code for the BMC. Let $n_j=\lceil(\log_2M_j)/(r-\delta)\rceil$. As $(r,r)\in\mathcal{C}$, for all sufficiently large $m$, there is an $(n_j,M_1',M_2')$ code with $\log_2M_k'\ge n_j(r-\delta)\ge\log_2M_j$ and with error probabilities at most $\epsilon$. Terminal $k$ sends the message $B_k+s_k$ modulo $M_k'$ with this code. If the shifts $s_1$ and $s_2$ were independent and uniform, the two messages would be independent and uniform whatever the joint law of $(B_1,B_2)$ is, and a decoding error would occur with probability at most $2\epsilon$; hence, there are fixed shifts for which this probability is at most $2\epsilon$, and these are used. Each terminal decodes, subtracts the shift, applies the Slepian--Wolf decoder to the result and to its estimates, and thus extends its estimates.

The length of the scheme is
\begin{equation}
n=\sum_{j\ \mathrm{real}}m_j+\sum_{j\ \mathrm{virtual}}n_j\le m\Bigl[N+\frac{I_{\mathrm{v}}}{r-\delta}+\kappa\delta\Bigr]+\kappa,\label{eq:len}
\end{equation}
where $\kappa=L\,[1+1/(r-\delta)]$.

\emph{Analysis:} Let $G$ be the event that, in every real step, at most $m_j$ copies are not left out in the ideal run, that every Slepian--Wolf decoder returns the correct symbols when it is applied to the data of the ideal run, and that every code is decoded correctly by both terminals. On $G$, by induction over the steps, the estimates of both terminals are their observations in the ideal run: the terminals agree on the copies of a real step, their transmissions are aligned, and the outputs are those of the ideal run. By the law of large numbers and by the choice of the codes, $\Pr\{G^{\mathrm{c}}\}\le5L\epsilon$ for all sufficiently large $m$.

Let $T_1=(O_{2j}^{(i)})_{i,j}$ be the observations of terminal~2 in the ideal run, and let $\hat{T}_1$ be its estimate at the end of the scheme, which is a function of $(W_2,Y^n)$ and equals $T_1$ on $G$. As $Y^n$ is a function of $(W_1,W_2)$,
\begin{align}
I(W_1;Y^n|W_2)&=H(Y^n|W_2)\ge H(\hat{T}_1|W_2)\nonumber\\
&\ge H(T_1|W_2)-H(T_1|\hat{T}_1,W_2).\nonumber
\end{align}
The copies are independent, and the chain rule over the steps of one copy gives $H(T_1|W_2)=m\sum_jH(O_{2j}|V_{2j})=m\,(I_{\mathrm{r}}+I_{\mathrm{v}})$. By Fano's inequality, $H(T_1|\hat{T}_1,W_2)\le1+5L\epsilon\,mL\log_2A$, where $A$ is the largest number of values of an observation. With \eqref{eq:len},
\begin{equation}
\frac{1}{n}I(W_1;Y^n|W_2)\ge\frac{m\,(I_{\mathrm{r}}+I_{\mathrm{v}}-5L^2\epsilon\log_2A)-1}{m\,[N+I_{\mathrm{v}}/(r-\delta)+\kappa\delta]+\kappa},\label{eq:mibound}
\end{equation}
and the same bound holds for $\frac{1}{n}I(W_2;Y^n|W_1)$, because the protocol is symmetric. The scheme is a pair of encoders of length $n$ with independent messages, so that, by \eqref{eq:limit}, the equal-rate point given by the right side of \eqref{eq:mibound} is achievable. Letting $m\to\infty$, and then $\epsilon\to0$ and $\delta\to0$, gives \eqref{eq:step}, since $\mathcal{C}$ is closed. This completes the proof.

\section{Best-Response Dynamic Program}\label{app:dp}
This appendix details the best response of Section~\ref{sec:search}. Let $\phi(m,m_1)=m\,h(m_1/m)$. For an existing type $\tau$ and an information set $v$ of $\tau$ at which a real division takes place, let $m_\tau(v)$ and $m_{\tau,1}(v)$ be the quantities $m(v)$ and $m_1(v)$ of \eqref{eq:ir} in the current strategy.

The dynamic program visits the decision tree of the new type of class $c$. A node of the tree is given by a stage, by the history of the new type, and by the list $\mathcal{L}$ of the existing types that are compatible with $c$ and with this history, each with its own history. There are three kinds of nodes.
\begin{enumerate}
\item \emph{Flag node:} For each flag of the new type, $\mathcal{L}$ is split according to the flags of its types, and the values of the resulting participation nodes are added. The flag with the largest sum is selected.
\item \emph{Participation node:} For each participation bit of the new type, $\mathcal{L}$ is split according to the participation bits of its types. If the new type or the types of a part do not participate, the part goes to the flag node of the next stage; otherwise, it goes to an input node. The bit with the largest sum of values is selected.
\item \emph{Input node:} Let $\mathcal{L}'$ be the list at the node, let $m$ be the total probability of its types, and let $m_1$ be the part of $m$ that sends 1. For the input $X\in\{0,1\}$ of the new type, the value is
\begin{multline}
-2\lambda m+X\,\phi(m,m_1)+V_0+V_1\\
+\sum_{\tau}\frac{p(\tau)}{\mu}\bigl[\phi\bigl(m_\tau(v)+\mu,\,m_{\tau,1}(v)+X\mu\bigr)\\
-\phi\bigl(m_\tau(v),\,m_{\tau,1}(v)\bigr)\bigr],\label{eq:dp}
\end{multline}
where the sum is over the types $\tau$ of $\mathcal{L}'$ that send 1, $v$ is the information set of $\tau$ at this division, and $V_0$ and $V_1$ are the values of the flag nodes of the next stage for the parts of $\mathcal{L}'$ with output 0 and with output 1. The input with the larger value is selected.
\end{enumerate}
In \eqref{eq:dp}, the first term is the cost of the real division, which is counted for both orders of a type pair in \eqref{eq:nr}; the second term is the information that the new type receives if it sends 1; and the sum is the change of the information that the existing types receive, written as a difference quotient because it is not linear in $\mu$. After the last stage, the value is zero. The value of the root is the estimate of $\partial\Phi/\partial\mu$, and the selected entries form the behavior table of the candidate type.

\section{Supplementary Material}\label{app:files}
The supplementary material consists of the following files; a text file that accompanies them gives the commands and the expected output.
\begin{itemize}
\item \path{bmc_strategies.json}: the four strategies of Table~\ref{tab:bounds} with $J=3$. For each of them, the file gives the fractions $a_k$ and, for every type, its class, its fraction $\varphi(\tau)$, and its behavior table of 365 entries, in an order that the file describes.
\item \path{bmc_verify.py}: evaluates \eqref{eq:nr}--\eqref{eq:rimrate} for these strategies, prints every term, and checks the two properties of Section~\ref{sec:rate}; it needs only the standard library of Python. With the option \path{--interval}, it encloses the same terms and the rates in ball arithmetic.
\item \path{bmc_upper_bound_certificate.json}: the certificate of Section~\ref{sec:eval}, that is, $\alpha$ and the 201 node values of $\theta$, and the parameters of the four-point law of Table~\ref{tab:law}.
\item \path{bmc_certificate_interval.py}: the branch and bound of Section~\ref{sec:eval} in interval arithmetic with either library, the enclosures of the four functionals for the four-point law, the test of Proposition~\ref{prop:cell} at random points, and the branch and bound that does not use it. The output of the runs that are reported in Section~\ref{sec:eval} is in \path{bmc_certificate_interval_log.txt}, and the $626\,879$ accepted cells are listed in \path{bmc_certificate_cells.npz}; the program also checks that the cells of this list tile the half $x\ge y$.
\item \path{bmc_upper_bound_check.py}: the checks of Section~\ref{sec:checks} on codes, the recomputation of the published bounds of Table~\ref{tab:bounds} and of the values that \cite{zbs86} reports for small alphabets, and the entries of Table~\ref{tab:anat}, in floating-point arithmetic.
\item \path{bmc_potential_search.py}: the evaluations and the linear programs of Section~\ref{sec:potential}.
\end{itemize}

\section*{Acknowledgment}
The strategy search, the derivations, the numerical evaluations, the verification programs, and the text of this paper, including the figures and the tables, were produced with the AI system Claude (Anthropic) under the direction of the author, who is responsible for the content.


\end{document}